\documentclass[a4paper,UKenglish]{lipics-v2021}
\usepackage{booktabs}
\usepackage{amssymb}
\usepackage{cite}
\usepackage{tikz}
\nolinenumbers

\hideLIPIcs
\title{Algorithmic Complexity of Maintaining Temporal Edge Covers}
\titlerunning{Maintaining Temporal Edge Covers}

\author{Duncan Adamson}{School of Computer Science, University of St Andrews, UK}{duncan.adamson@st-andrews.ac.uk}{https://orcid.org/0000-0003-3343-2435}{}

\author{George B. Mertzios}{Department of Computer Science, Durham University, UK}{george.mertzios@durham.ac.uk}{https://orcid.org/0000-0001-7182-585X}{}

\author{Paul G. Spirakis}{School  of Computer Science and Informatics, University of Liverpool, UK}{p.spirakis@liverpool.ac.uk}{https://orcid.org/0000-0001-5396-3749}{}

\funding{George B.~Mertzios is supported by the EPSRC grant EP/P020372/1. 
Paul G.~Spirakis is supported by the EPSRC grant EP/P02002X/1.}

\authorrunning{Duncan Adamson, George B. Mertzios, and Paul G. Spirakis}

\Copyright{Duncan Adamson, George B. Mertzios, and Paul G. Spirakis}

\EventLongTitle{}
\EventShortTitle{}
\EventAcronym{}
\EventYear{}
\EventDate{}
\EventLocation{}
\DeclareMathOperator{\OPT}{OPT}
\DeclareMathOperator{\cost}{cost}
\newcommand{\Wone}{\mathrm{W}[1]}
\newcommand{\E}{\mathbb E}

\newcommand{\problemdef}[3]{
	\begin{center}\fbox{
	\begin{minipage}{0.95\textwidth}
        \vspace{3pt}
		\noindent
		\textsc{#1}
		\vspace{5pt}\\
		\setlength{\tabcolsep}{3pt}
		\begin{tabularx}{\textwidth}{@{}lX@{}}
			\text{Input:}     & #2 \\
			\text{Question:}  & #3
		\end{tabularx}
	\end{minipage}}
	\end{center}
}

\newcommand{\TG}{\mathcal{G}}
\newcommand{\conf}{\mathrm{conf}}
\newcommand{\bad}{\mathrm{bad}}
\newcommand{\Start}{\mathrm{start}}
\newcommand{\End}{\mathrm{end}}

\usetikzlibrary{arrows.meta,decorations.pathreplacing}

\usepackage{enumitem}

\usepackage[textsize=footnotesize,color=green!40]{todonotes}

\theoremstyle{definition}
\newtheorem{proofexample}{Example}[theorem]
\theoremstyle{claimstyle}
\newtheorem{proofclaim}[proofexample]{Claim}

\begin{document}
\maketitle
\begin{abstract}
An edge cover on a (static) graph is a collection of edges such that each vertex in the graph is incident to at least one edge in this set. In this paper, we generalise the edge cover problem to temporal graphs, introducing the \emph{temporal edge cover sequence problem}. In this problem, we ask for a sequence of edge covers for a temporal graph, with the $t^{th}$ edge cover covering the $t^{th}$ snapshot of the graph. As an optimisation problem, our goal is to minimise the number of times an edge is \emph{added} to a cover, with edges being automatically removed from the cover in any snapshot in which they are inactive.

We show that this problem is NP-complete even when the underlying graph is a tree with radius~3, and that there exists no PTAS in the same setting (unless P = NP). This contrasts with the edge cover problem for static graphs, where a cover of minimum cardinality can be found in polynomial time. On the positive side, we first show that, if the underlying graph is a path or cycle, we can compute an optimal solution in $O(nT)$ time, and we present a general $2$-approximation algorithm running in $O(nT + L)$ time, where $L$ is the sum of the number of active edges per snapshot. We further provide several improved approximation algorithms, giving a $(2 - 1/(2\ell))$-approximation, where $\ell$ is the longest sequence of snapshots in which the same edge is active, and a $55/28$-approximation when the underlying graph is a tree. Finally, we look at parameterised complexity, focusing on the number $k$ of vertices with \textit{degree at least three} in the underlying graph. 
We show $\Wone$-hardness for $k$ alone (even on trees with radius 4), while providing for general graphs FPT-algorithms for $k + \ell$, and for $k + \Delta$, where $\Delta$ is the maximum degree in any snapshot of the graph.
\end{abstract}

\section{Introduction}\label{sec:intro}

Graphs are the primary tool used to mathematically model networks; however, the static structure of graphs limits the depth of information which can be modelled. Temporal graphs are a generalisation in which, instead of having a single static edge set, we have an evolving sequence of edge sets, where edges may become active or inactive over time. Consider the difference between a physical rail network and train timetables: while the rails themselves remain static, the reachability between stations changes over time based on when trains leave each station.
%
A central research direction asks how classical graph problems behave once the time dimension is introduced. For connectivity, matching, colouring, vertex cover and dominating set, the answer is often that the temporal version is much harder than its static counterpart, and that it stays hard even on very simple underlying structures~\cite{KempeKK02,Akrida2020,HammKMS22,HerrmannKMS26,MertziosMNZZ23,mertzios2021sliding,cioni}.

In this paper, we study this question for \emph{edge covers}. An edge cover of a graph is a set of edges such that every vertex is an endpoint of at least one of them. Unlike most covering problems, a minimum edge cover can be computed in polynomial time.
Edge covers model situations in which every participant must be paired with at least one partner, for example, every sensor needs a neighbour that relays or monitors its data. The goal is, in general, to minimise the size of this set as a means to save resources.

\subparagraph*{Our Problem.}
In a dynamically changing network, a cover cannot be fixed once and for all; it has to be \emph{maintained} over the changing edge sets. Let $\mathcal{G}=G_1,G_2,\dots,G_T$ be a temporal graph with (static) snapshots $G_t=(V,E_t)$. A \emph{temporal edge cover sequence} is a sequence $C=C_1,\dots,C_T$ with $C_t\subseteq E_t$, such that $C_t$ covers every (non-isolated) vertex in $G_t$. As a means to allow all temporal graphs to be coverable, we relax the requirement that every vertex be covered, allowing isolated vertices to remain uncovered. The cost of $C$ is the number of \emph{insertions},
that is, $\cost(C) \;=\; |C_1| \;+\; \sum_{t=2}^{T} |C_t\setminus C_{t-1}|$.

\textsc{Temporal Edge Cover Sequence} (\textsc{TECS}) asks, given a temporal graph $\mathcal{G}$ and a budget $h$, whether there is a temporal edge cover sequence of cost at most $h$. Removing an edge from the cover is free, and an edge that disappears from the graph leaves the cover automatically; if it reappears later and is used again, it is paid for again.
%
The insertion cost captures the fact that, in many applications, the expensive part of a link is to \emph{establish} it, while keeping an established link alive costs little or nothing. 

\subsection{Related work}

There have been several covering and packing problems generalised to temporal graphs. In \textsc{Temporal Vertex Cover} and its sliding-window version, every edge must be covered by an endpoint at some time step in which it is present, or in every window of $\Delta$ consecutive time steps, respectively~\cite{Akrida2020}. The sliding-window version is NP-hard already when the underlying graph is a path or a cycle~\cite{HammKMS22}. Herrmann et al.\ studied temporal dominating set and vertex cover under restrictions of the snapshot and underlying degree~\cite{HerrmannKMS26}. Temporal matchings~\cite{MertziosMNZZ23} and sliding-window colourings~\cite{mertzios2021sliding} also turn problems that are polynomial on static graphs into NP-hard ones on temporal graphs.\looseness=-1

The most relevant work to this paper is that of Cioni et al.~\cite{cioni}, who introduced temporal matching and \textsc{Temporal Edge Cover}, in which an edge is paid for once, as opposed to being paid for every time it is added to the cover. We note that our model is equivalent when $T = 2$, and indeed their proof of NP-hardness under that constraint applies directly to our problem. On the other hand, their results on the hardness of approximation within a factor of $b\log T$ for any constant $b<1$ (unless P = NP), and the complementing $O(\log T)$-approximation do not translate to our problem.

%
A related line of work selects \emph{activity intervals} rather than edges: in network untangling~\cite{RozenshteinTG21} and in timeline vertex cover and timeline dominating set~\cite{HerrmannKMS25ipec}, every vertex chooses few time intervals of activity that must explain or cover the interactions of the temporal graph. We show that \textsc{TECS} is likewise an interval-selection problem, but with the intervals given by the active periods of edges and each interval covering two vertices.

%
%
In multistage optimisation, a sequence of instances is given, and one seeks a solution for each, with a penalty for changing the solution between consecutive stages. While there has been a large body of work in this area \cite{BampisELP18,EisenstatMS14,FluschnikNRZ22,GuptaTW14, HeegerHKNRS21}, we focus particularly on two papers, the work of Adamson,
Mertzios and Spirakis~\cite{Adamson2026a} on maintaining temporal colourings, and the work by Davot, Enright and Larios-Jones~\cite{Davot2026Reconfiguration} on \emph{reconfiguration problems}, where tokens move along active edges to keep a vertex set feasible (for some definition such as forming an independent set or a dominating set) in every snapshot. In \cite{Adamson2026a}, the authors show that the problem of maintaining a \emph{bipartite colouring} on a temporal graph while attempting to minimise the number of colour changes is NP-hard, and hard to approximate within any constant factor. In \cite{Davot2026Reconfiguration}, the authors show that their problems are hard in general, while being FPT in the lifetime of the graph plus the treewidth of the underlying graph.

\subsection{Our contributions}

We split our results into three subsections: \emph{hardness}, \emph{approximation}, and \emph{parameterisation}. The main results are as follows:
\begin{itemize}
    \item \textbf{Hardness}: We show that \textsc{TECS} is NP-complete even when the underlying graph is a tree of radius three and every snapshot is a disjoint union of paths, or when the underlying graph is a $3 \times 4n$ grid. Further, in the case that the underlying graph is a tree, we show that there is no polynomial-time approximation scheme (PTAS) unless P = NP.
    \item \textbf{Approximation}: We provide an efficient $2$-approximation algorithm, taking time linear in the input size of the graph, alongside a $(2 - 1/(2\ell)) $-approximation by rounding a solution to a linear programming formulation, and a $(2 - 1/28)$-approximation when the underlying graph is a tree. Here $\ell$ denotes the length of the longest \emph{active period}, the number of snapshots in which an edge is contiguously active.
    \item \textbf{Parameterisation}: We focus on the parameter of the number of \emph{branching vertices}, the vertices in the underlying graph with degree $\geq 3$. Letting $k$ denote the number of such vertices, we prove that the problem is $\Wone$-hard with respect to this parameter (even on trees with radius 4), by providing a non-trivial parameterised hardness reduction. On the other hand, we prove that, on general graphs, the problem is fixed-parameter tractable (i)~with respect to $k + \ell$, 
    (ii)~with respect to $k + \Delta$, where $\Delta$ is the maximum degree of any vertex in any snapshot, 
    and (iii)~with respect to the maximum number $f$ of edges incident to any of the branching vertices in any single snapshot.
\end{itemize}
We refer to Table \ref{tab:results} for a more comprehensive overview of the headline results. 

\begin{table}[t]
\caption{Our results for \textsc{TECS}. Here $n$ is the number of vertices, $T$ the
lifetime, $L=\sum_t|E_t|$ the number of edge appearances, $\ell$ the longest
active period, $k$ the number of branching vertices, $\Delta$ the maximum degree of any vertex in any snapshot, $\Delta_U$ the maximum degree of the underlying graph, $f$ the
largest number of edges at branching vertices within one snapshot, and $\kappa$
the treewidth of the underlying graph.}
\label{tab:results}
\centering
\small
\begin{tabularx}{\textwidth}{@{}lX@{}}
\toprule
\textbf{Setting} & \textbf{Result} \\
\midrule
\multicolumn{2}{@{}l}{\emph{Classical complexity}}\\
Underlying path or cycle & Solvable in $O(nT)$ time. \\
Underlying tree of radius $3$ & NP-complete, even if every snapshot is a disjoint union of paths; no PTAS unless P${}={}$NP. \\
Underlying $3\times 4n$ grid & NP-complete. \\
\midrule
\multicolumn{2}{@{}l}{\emph{Approximation}}\\
General graphs & $2$-approximation in linear time $O(nT+L)$. \\
General graphs & $(2-\frac{1}{2\ell})$-approximation by LP rounding. \\
General graphs & $(2-\frac{1}{\Delta_U+1})$-approximation via edge colourings. \\
Underlying tree & $\frac{55}{28}$-approximation. \\
Local exchanges & For every $b$, the union of minimum local covers can have ratio tending to $2$ while no exchange that adds at most $b$ active periods improves it. \\
\midrule
\multicolumn{2}{@{}l}{\emph{Parameterised complexity}}\\
Underlying tree & W[1]-hard for $k$. \\
General graphs & XP in $k$; FPT in $k+\ell$, in time $O\big(nT+(k+1)(T+L)(\ell+1)^{k}\big)$. \\
General graphs & FPT in $k+\Delta$, and FPT in $f$ alone. \\
General graphs & FPT in $T+\kappa$. \\
\bottomrule
\end{tabularx}
\end{table}

\paragraph*{AI Disclosure Statement}

During the preparation, we entered our human-proved results, as well as proof ideas for other results, to ChatGPT Astra for deriving stronger versions of the results, across all three sections. It was additionally used to help in the final write-up of the paper. All results have been checked and verified by the authors of the paper, and we take full responsibility for this work.\looseness=-1

\section{Preliminaries}\label{sec:pre}

We denote a (static) undirected graph by $G=(V,E)$, where $V$ and $E$ are the sets of vertices and edges of $G$, respectively. An edge $e\in E$ with endpoints $u$ and $v$ is denoted by $e=uv$. 
Given a pair of integers $i, j \in \mathbb{Z}$, we denote by $[i, j]$ the set $\{i, i + 1, \dots, j\}$, with $[i, i] = \{i\}$ and $[i, j] = \emptyset$ if $i > j$. We denote by $[T]$ the set $[1, T]$.

A temporal graph is an explicitly given sequence
$\mathcal{G} = G_1, G_2, \ldots, G_T $ of static graphs, each defined over a common vertex set $V$, with $G_t=(V,E_t)$. For every $t\in[T]$, we call the static graph $G_t$ the \emph{$t^{th}$ snapshot} of $\mathcal{G}$. The \emph{lifetime} of $\mathcal{G}$ is the number $T$ of snapshots in the sequence.
The \emph{underlying graph} of a given temporal graph $\mathcal{G} = G_1, G_2, \dots, G_T$, denoted $U(\mathcal{G})$, is the graph formed by the union of all edge sets in the snapshots of $\mathcal{G}$, formally $U(\mathcal{G}) = (V, \bigcup_{t \in [T]} E_t)$.

Unless otherwise stated, we assume that $n$ is the number of vertices in the temporal graph, $m$ is the number of edges in the underlying graph, and $L$ is the number of edge appearances over all snapshots, formally $n=|V|$, $m=|E|$, and $L=\sum_{t\in[T]} |E_t|$, where $\mathcal{G} = G_1, G_2, \dots, G_T$, and $U(\mathcal{G}) = (V, E)$.
The \emph{demand times} of a vertex $v \in V$ are the set of time indices where there is at least one edge incident to $v$, formally $D_v=\{t\mid\deg_{G_t}(v)>0\}$. 

A \emph{temporal edge cover sequence} is a sequence $\mathcal C = C_1, C_2, \dots, C_T$ of edge covers of the snapshots $G_1, G_2,\ldots,G_T$, respectively, where, for every $t$, $C_t\subseteq E_t$ and $C_t$ covers every non-isolated vertex in snapshot $G_t$. 
That is, for every $v \in V$, either $\deg_{G_t}(v) = 0$ or there is a vertex $u\in V$ such that $uv\in C_t$. 
Equivalently, a temporal edge cover sequence meets every vertex demand, i.e., for every vertex $v$ and every $t\in D_v$, $C_t$ contains at least one edge incident to $v$. 
The \emph{cost} of a temporal edge cover sequence is given by
\[
  \cost(\mathcal C)=\vert C_1 \vert + \sum_{t=2}^T |C_t\setminus C_{t-1}|.
\]
That is, $\cost(\mathcal C)$ measures the number of edges that are \textit{introduced} at some edge cover $C_t$ and were not included in $C_{t-1}$. We study the following problem.
\problemdef{\textsc{Temporal Edge Cover Sequence (TECS)}}{A temporal graph $\mathcal{G} = G_1, G_2, \ldots, G_T $ and an integer $h\in \mathbb{N}$.}{Does there exist a temporal edge cover sequence $\mathcal{C}$ of $\mathcal{G}$ such that $\cost(\mathcal C)\leq h$?}
The optimisation version of \textsc{TECS} is, given a temporal graph $\mathcal{G}$, to compute a temporal edge cover sequence of minimum cost. We denote
the minimum cost by $\OPT$.

An \emph{active period} (or simply \emph{period}) of an edge $e$ is an interval $[s,z]$ with
$1\le s\le z\le T$ such that $e\in E_t$ for all $t\in[s,z]$ and
$e\notin E_{s-1}\cup E_{z+1}$. Here $E_0=E_{T+1}=\emptyset$.
For each $e\in E$, let $A_e$ be the set of its periods,
and let $\mathcal A=(A_e)_{e\in E}$ be the family of these sets.
Whenever we refer to a set of periods, each period is understood
to be associated with its edge. Thus, the same interval $[s,z]$ on two
different edges denotes two distinct periods in such a set. There are
$\sum_{e\in E}|A_e| \leq L$ periods in total, since each
period accounts for at least one edge appearance.
A period $[s,z]$ of $e$ covers $(v,t)$ if $v$ is an endpoint
of $e$ and $t\in[s,z]$. For each $v\in V$ and $t\in D_v$,
let $D_{v,t}$ be the set of periods covering $(v,t)$, called
the \emph{demand} at $(v,t)$.

\begin{lemma}[Normalisation]\label{lem:normal}
Given a temporal edge cover sequence $\mathcal C$, there is a cover
$\mathcal C'$ where $\cost(\mathcal{C}')\leq\cost(\mathcal C)$ such that if
$e\in C_t$ and $t\in[s,z]$ for some $[s,z]\in A_e$, then
$e\in C'_u$ for every $u\in[s,z]$.
\end{lemma}

\begin{proof}
For each $e\in E$ and $[s,z]\in A_e$, select $e$ throughout
$[s,z]$ if $\mathcal C$ uses $e$ there. Coverage is preserved.
Each used period contains at least one insertion in $\mathcal C$,
since $e\notin E_{s-1}$. In $\mathcal C'$ it contains exactly one
insertion, at time $s$. The periods of each edge are separated by
a snapshot in which that edge is absent, so the cost is the number
of selected periods.
\end{proof}

By Lemma~\ref{lem:normal}, it suffices to choose a minimum number
of periods from the sets $A_e$ that together meet every vertex demand. 
An active period $[s,z]\in A_e$ of an edge $e$ is \emph{forced} if there is some
$t \in [s, z]$ such that one of the endpoints of $e$ is only incident to
$e$ in $G_t$.
Every temporal edge cover sequence must contain all forced active periods. 

We use the following notation throughout this paper:

\[
\begin{array}{cc}
B=\{v\in V\mid\deg_{U(\mathcal G)}(v)\ge3\}, \qquad & k=|B|, \\ 
\ell=\max_{e\in E,\,[s,z]\in A_e}(z-s+1), \qquad & \Delta=\max_{v\in V,\,t\in[T]}\deg_{G_t}(v).
\end{array}%
\]
Here, $B$ is the set of vertices with degree at least three, which we call \emph{branching} vertices, 
and $\ell$ is the length of the \emph{longest active period}. 
Let $F_t=\{e\in E_t\mid e\cap B\ne\emptyset\}$ be the
set of edges incident to at least one vertex of $B$ in snapshot $G_t$, let $f=\max_{t\in[T]}|F_t|$, and let $\kappa$ be the treewidth of $U(\mathcal G)$. A normalised cover specifies a set of selected periods $S_e\subseteq A_e$ for each edge $e$. We can convert the set of periods into a temporal edge cover sequence, $C_1,\ldots,C_T$, by including $e$ in $C_t$ if
$t\in[s,z]$ for any selected period $[s,z]\in S_e$.

\subsection{An optimal algorithm for paths and cycles}\label{sec:path}

Our first result is that we can find a temporal edge cover sequence of minimum cost in $O(nT)$ time when the underlying graph is a path or a cycle. This will be used later as a subroutine in our FPT algorithms; however, it is nonetheless an interesting result in and of itself. We start with a combinatorial observation on the active periods of the edges.

\begin{lemma}\label{lem:equal-path}
After selecting the forced periods, any vertex $v$ of degree two in $U(\mathcal{G})$ that is non-isolated and uncovered at time $t$ is incident to a pair of edges, $e_1, e_2$, such that there exists some active period $[s, z]$ where $[s, z] \in A_{e_1} \cap A_{e_2}$ and $t \in [s, z]$.

\end{lemma}

\begin{proof}
Let $[s_1, z_1] \in A_{e_1}$ be the active period of $e_1$ covering $t$, and let $[s_2, z_2] \in A_{e_2}$ be the active period of $e_2$ covering $t$.

If $s_1<s_2$, then $e_1$ is active at time $s_2-1$, whereas $e_2$ is absent by maximality of its period starting at $s_2$. Thus $e_1$ is the only edge incident to $v$ in $G_{s_2-1}$, forcing its period and covering $v$ at time $t$. The case $s_2<s_1$ is symmetric. Similarly, if $z_1<z_2$, then only $e_2$ is active at $v$ at time $z_1+1$, forcing its period; the case $z_2<z_1$ is symmetric. Hence $s_1=s_2$ and $z_1=z_2$.

\end{proof}

Using Lemma~\ref{lem:equal-path}, we now provide our key algorithmic tool. First, we construct a graph $J$, with one vertex for each unforced period of each edge, connecting each pair of vertices representing incident edges within the same period. Observe that, by Lemma~\ref{lem:equal-path}, this forms a disjoint union of paths and cycles. By finding a minimum vertex cover of this graph, computable in time linear in the number of vertices, we find a minimum-cost temporal edge cover sequence by selecting the periods corresponding to the vertices in the vertex cover.

\begin{theorem}\label{thm:path}
On a temporal graph whose underlying graph is a path or a cycle, 
\textsc{TECS} is solvable in $O(nT)$ time.
\end{theorem}

\begin{proof}
Each connected component of $J$ has a common interval $[s,z]$.
There is at most one period with these endpoints in any $A_e$,
and adjacency in $J$ requires consecutive underlying edges. Thus every component on an underlying path is itself a path, possibly a singleton. On a cycle, a component can also be a cycle. On a path of $s$ periods select positions $2,4,\ldots,2\lfloor s/2\rfloor$. The disjoint consecutive pairs give a matching lower bound of $\lfloor s/2\rfloor$. On a cycle, $\lceil s/2\rceil$ periods suffice by alternation and are necessary since each selected period covers at most two cycle edges.
Once we have completed this process, we add all forced periods to construct the cover.
The auxiliary graph $J=(V_J,E_J)$ can be constructed in $O(nT)$ time. Computing vertex covers of its components takes $O(|V_J|)$ time, and $|V_J|\le nT$.
\end{proof}

\section{Computational Hardness}\label{sec:hardness}

We now provide our results on the computational hardness of this problem. We note that the existing results by Cioni et al.~\cite{cioni} provide an immediate hardness result even when $T = 2$. We show that the problem remains hard, even when the underlying graph is a tree of radius three, or a three-row grid. Further, we show that no polynomial-time approximation scheme exists even when the underlying graph is a tree with a radius of three. We start with our stronger reduction.

\subsection*{NP-completeness and inapproximability on trees}

\begin{theorem}\label{thm:treehard}
\textsc{TECS} is NP-complete, even when the underlying graph is a tree of radius three and every snapshot is a disjoint union of paths and isolated vertices. Further, the optimisation version of \textsc{TECS} admits no PTAS unless $\mathrm P=\mathrm{NP}$.
\end{theorem}

\begin{proof}
We reduce from \textsc{Max-(3,4)-SAT}, the restriction of \textsc{Max-3-SAT} in which each clause contains three distinct variables and each variable occurs in exactly four clauses. This problem admits no PTAS unless
$\mathrm P=\mathrm{NP}$~\cite{bks}. Let $\Phi$ be an input formula with variables $x_1,\ldots,x_n$ and clauses $C_1,\ldots,C_q$.
We write $x_{i,j}$ for the occurrence of
variable $x_i$ in clause $C_j$, and record whether that occurrence is positive or negative. Let $\mathcal{I}$ be the set of index pairs denoting which variables occur in which clauses, formally $\mathcal{I} = \{(i, j) \mid x_i \text{ occurs in } C_j\}$. There are $\vert\mathcal I\vert=3q$ literal occurrences.

We call two distinct literal occurrences \emph{incompatible} if they belong to the same clause or are occurrences of the same variable with opposite signs. Let $f_1,\ldots,f_M$ enumerate the incompatible pairs, where each
$f_k$ is a two-element subset of $\mathcal I$. A set of occurrences
containing no incompatible pair is \emph{compatible}. Such a set
specifies consistent literals from distinct clauses, so making all
of them true satisfies at least as many clauses as the size of the
set. Conversely, an assignment satisfying $s$ clauses gives a
compatible set of size $s$ by choosing one true occurrence from
each satisfied clause. Thus, the maximum size of a compatible set
is $s^*$, the maximum number of clauses that can be satisfied
simultaneously.

\medskip
\noindent\textbf{Construction.}
We construct a temporal graph $\mathcal G_\Phi$ whose underlying
tree has one branch for each occurrence of a variable in a clause.

\noindent
\emph{Vertex set.}
For each $(i,j)\in\mathcal I$, we introduce four vertices
$v_{i,j},w_{i,j},z_{i,j},h_{i,j}$. Together with the root $r$, they
form the vertex set of our tree, formally $V=\{r\} \cup \bigcup_{(i,j)\in\mathcal I} \{v_{i,j},w_{i,j},z_{i,j},h_{i,j}\}$.

\noindent
\emph{Edge set.}
Let $\alpha=(i,j)$ and $v_\alpha = v_{i, j}, w_{\alpha} = w_{i, j}, z_{\alpha} = z_{i, j}$ and $h_{\alpha} = h_{i, j}$. The
underlying edge set is $E=\bigcup_{\alpha\in\mathcal I}
\{rv_\alpha, v_\alpha w_\alpha, w_\alpha z_\alpha,    v_\alpha h_\alpha\}$. The branch for $\alpha$ contains the path $r,v_\alpha,w_\alpha,z_\alpha$ and the leaf $h_\alpha$ adjacent to $v_\alpha$. We call $v_\alpha h_\alpha$ the \emph{guard edge} of this branch.

\noindent
\emph{Temporal structure.}
We now construct the snapshots of the temporal graph. Let $T=2M+1$ and $\mathcal G_\Phi=(G_1,\ldots,G_T)$, where
$G_t=(V,E_t)$. For $t\in[T]$, let $S_t=f_k$ if $t=2k$
for some $k\in[M]$, and let $S_t=\emptyset$ if $t$ is odd.
We set $E_t=
  \bigcup_{\alpha\in\mathcal I}
     \{v_\alpha w_\alpha, w_\alpha z_\alpha\}
  \cup\{rv_\alpha \mid\alpha\in S_t\}
  \cup\{v_\alpha h_\alpha \mid \alpha\in\mathcal I\setminus S_t\}$.

The two edges $v_\alpha w_\alpha$ and $w_\alpha z_\alpha$
are therefore active throughout the lifetime. The guard edge
is active exactly when the corresponding root edge is absent.
Each occurrence belongs to an incompatible pair with another
occurrence in its clause, so every root edge appears in some
snapshot. Hence $U(\mathcal G_\Phi)=(V,E)$, a tree of depth three
when rooted at $r$. Leaves $z_\alpha$ on different branches are six edges apart, so the radius is exactly three. In the snapshot $G_{2k}$, the two branches
corresponding to $f_k$ join through $r$ to form a six-edge path.
All other nontrivial components in $G_{2k}$, and all nontrivial
components in odd snapshots, are three-edge paths.
Figure~\ref{fig:tree-snapshots} shows the two branches in consecutive
snapshots.

\begin{figure}[tb]
\centering
\begin{tikzpicture}[x=.69cm,y=.73cm,
  every node/.style={font=\small},
  vertex/.style={circle,fill,inner sep=1.3pt},
  active/.style={line width=.7pt},
  absent/.style={densely dashed,gray,line width=.5pt}]
  \foreach \offset/\before in {0/1,5.5/0} {
    \begin{scope}[xshift=\offset cm]
      \draw[active] (0,0)--(2,0) (4,0)--(6,0);
      \ifnum\before=1
        \draw[absent] (2,0)--(4,0);
        \draw[active] (2,0)--(2,1.1) (4,0)--(4,1.1);
        \node[below] at (3,-.68) {Odd snapshot $G_{2k-1}$};
      \else
        \draw[active] (2,0)--(4,0);
        \draw[absent] (2,0)--(2,1.1) (4,0)--(4,1.1);
        \node[below] at (3,-.68) {Even snapshot $G_{2k}$};
      \fi
      \node[vertex,label=above:$r$] at (3,0) {};
      \node[vertex,label=below:$z_\alpha$] at (0,0) {};
      \node[vertex,label=below:$w_\alpha$] at (1,0) {};
      \node[vertex,label=below:$v_\alpha$] at (2,0) {};
      \node[vertex,label=above:$h_\alpha$] at (2,1.1) {};
      \node[vertex,label=below:$v_\beta$] at (4,0) {};
      \node[vertex,label=below:$w_\beta$] at (5,0) {};
      \node[vertex,label=below:$z_\beta$] at (6,0) {};
      \node[vertex,label=above:$h_\beta$] at (4,1.1) {};
    \end{scope}
  }
\end{tikzpicture}
\caption{The branches corresponding to the incompatible pair
$f_k=\{\alpha,\beta\}$. Solid edges are active and dashed edges are
absent. In $G_{2k-1}$, the guard edges are active and the root is
isolated. In $G_{2k}$, the root edges connect the branches into a
six-edge path, and both guard leaves are isolated.}
\label{fig:tree-snapshots}
\end{figure}
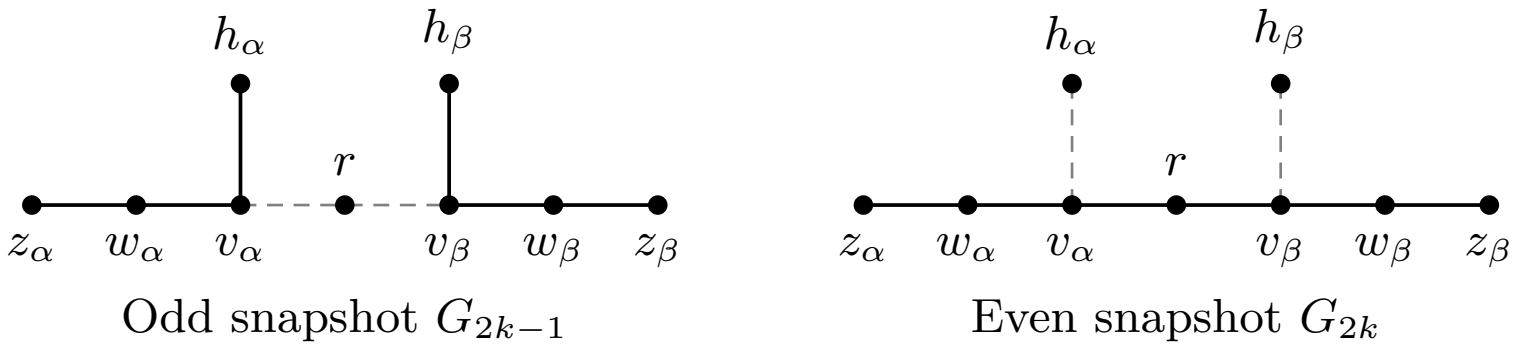

\medskip
\noindent\textbf{Cost and recovery.}
We assume that our cover has been normalised using Lemma~\ref{lem:normal}. Let $S\subseteq
\mathcal I$ contain the occurrences $\alpha$ for which the
cover omits $v_\alpha w_\alpha$, and let $u(S)$ count the
incompatible pairs contained in $S$.

The leaves $z_\alpha$ force all $3q$ edges $w_\alpha z_\alpha$ to be included in the cover.
The leaf $h_\alpha$ forces the guard edge $v_\alpha h_{\alpha}$ into the cover whenever it is active.
If the occurrence $\alpha$ belongs to $d_\alpha$ incompatible
pairs, its guard edge is absent at $d_\alpha$ isolated even-indexed snapshots and therefore has $d_\alpha+1$ periods. Since
$\sum_{\alpha\in\mathcal I}d_\alpha=2M$, the guard edges cost
$3q+2M$. The selected edges $v_\alpha w_\alpha$ cost $3q-|S|$.

At time $2k$, the root requires at least one of the two root
edges corresponding to $f_k$. If both occurrences in $f_k$
belong to $S$, then neither branch vertex is covered
by its corresponding edge $v_\alpha w_\alpha$, so both root edges are needed.
Otherwise, one root edge suffices. We choose the edge to the
uncovered branch vertex if there is one, and either root edge
if both branch vertices are already covered. The intervening
odd snapshots separate all root-edge appearances, so the root
edges cost $M+u(S)$. The minimum cost for fixed $S$ is thus $9q+3M-|S|+u(S)$.

From $S$, we delete one endpoint of each incompatible pair still
contained in it, observing that at most $u(S)$ deletions produce a compatible set, and hence an assignment satisfying at least $|S|-u(S)$ clauses. Conversely, taking $S$ to be a largest compatible set
gives $|S|=s^*$ and $u(S)=0$. Therefore $\OPT=9q+3M-s^*$.

Moreover, from any cover of cost $c$ we can recover in polynomial
time an assignment satisfying $s$ clauses with
$s^*-s\le c-\OPT$.

There are $3q$ pairs of occurrences in the same clause. A variable
with $p$ positive occurrences contributes at most $p(4-p)\le4$
complementary pairs. As there are $3q/4$ variables, $M\le6q$.
The temporal graph can therefore be constructed explicitly in
polynomial time.

\medskip
\noindent\textbf{Decision hardness.}
Given a target of $h$ satisfied clauses, we set the temporal budget
to $b=9q+3M-h$. The optimum identity gives $\OPT\le b$ if and
only if $s^*\ge h$. The gap theorem for
\textsc{Max-(3,4)-SAT}~\cite[Theorem~1]{bks} implies NP-hardness
of this threshold problem. Membership in NP follows by checking
coverage and counting insertions in the given snapshots.

\medskip
\noindent\textbf{Approximation hardness.}
A uniformly random assignment satisfies at least $q/2$ clauses
in expectation, so $s^*\ge q/2$ and
$\OPT\le27q\le54s^*$. For any fixed $0<\varepsilon<1$, a
$(1+\varepsilon/54)$-approximate temporal cover would yield an
assignment satisfying at least $(1-\varepsilon)s^*$ clauses.
The gap theorem therefore rules out a PTAS unless
$\mathrm P=\mathrm{NP}$.
\end{proof}

\subsection*{NP-completeness on full three-row grids}\label{sec:grid}

We now extend our hardness results to $3 \times 4n$ temporal grids.

\begin{theorem}\label{thm:grid-hardness}
\textsc{TECS} is NP-complete, even when the underlying graph is the full $3\times 4n$ grid, by reduction from Vertex Cover, where $n$ is the number of vertices of the source instance.
\end{theorem}

We reduce from \textsc{Vertex Cover}. Each vertex of the
input graph is represented as a gadget in the first two rows of the grid, with an edge that can be selected throughout the main snapshots. Each edge of the input graph is represented by a snapshot with an even time index, in which a path along
the third row joins its two endpoint gadgets. By
Lemma~\ref{lem:even-path-grid}, covering this path costs one additional insertion precisely when neither endpoint is represented by a selected vertex gadget edge. The last snapshot contains the full grid and contributes a fixed cost.

\begin{lemma}[An even path with optional endpoint obligations]\label{lem:even-path-grid}
Given a path of even length $2s$ in which the start and end vertices are connected to some neighbouring vertex not in the path, and all other vertices have degree two, the minimum number of path edges to cover all vertices in the path is either $s$, if at least one of the endpoints is covered by some edge not in the path, or $s + 1$ if neither endpoint is covered.
\end{lemma}

\begin{proof}
Let $x_0,x_1,\ldots,x_{2s}$ be the vertices of the path in order.
Covering the $2s-1$ internal vertices requires at least $s$ edges. If both endpoints also require coverage, there are $2s+1$ vertices to cover, so at least $s+1$ edges are needed. If $x_0$ is already covered, the $s$ edges $x_{2j-1}x_{2j}$, $j\in[s]$, cover the remaining vertices. Reversing the path handles the case in which $x_{2s}$ is already covered. If neither endpoint is covered, adding $x_0x_1$ to the same $s$ edges covers the whole path. 
\end{proof}

\begin{proof}[Proof of Theorem~\ref{thm:grid-hardness}]
Let $Q=(W,F)$ be the input graph for \textsc{Vertex Cover}, where
$W=\{w_1,w_2,\ldots,w_n\}$, $F=\{f_1,\ldots,f_M\}$ and $M\ge1$.
We may assume that $Q$ has no isolated vertices, since deleting them
preserves the minimum vertex cover size $\tau(Q)$.

\medskip
\noindent\textbf{Construction.}

\emph{Vertex set.}
The vertex set of the temporal graph is $V=\{v_{r,c} \mid r\in[3],\ c\in[4n]\}$, with $N=|V|=12n$.
For each $i\in[n]$, let $c_i=4i-3$. The gadget for $w_i$ uses
the four vertices $v_{1,c_i}$, $v_{1,c_i+1}$, $v_{2,c_i}$ and
$v_{2,c_i+1}$. The gadgets have disjoint vertex sets.

\emph{Underlying graph.}
Let $H=(V,E)$ be the full $3 \times 4n$ rectangular grid. Its undirected edge
set consists of the horizontal and vertical edges $E={}\{v_{r,c}v_{r,c+1}\mid r\in[3],\ c\in[4n-1]\}{}\cup\{v_{r,c}v_{r+1,c}\mid r\in[2],\ c\in[4n]\}$.
The edges of the gadget for $w_i$ are $p_i=v_{2,c_i}v_{1,c_i},
 s_i=v_{1,c_i}v_{1,c_i+1},
 g_i=v_{2,c_i}v_{2,c_i+1}$.
The edge $p_i$ represents selecting $w_i$ for the vertex cover, $s_i$ has a leaf endpoint
in the main snapshots, and $g_i$ is the guard edge of the gadget.

\emph{Snapshot structure.}
Let $\mathcal G_Q=(G_1,\ldots,G_T)$, with $T=2M+3$ and $G_t=(V,E_t)$. The first $2M+1$ snapshots are the main snapshots, while the last two serve to ensure that all edges in the underlying grid are used at least once. For each $j\in[M]$,
let $f_j=w_iw_h$ with $i<h$. Let $P_j$ be the path from
$v_{2,c_i}$ to $v_{3,c_i}$, along row three to $v_{3,c_h}$, and
then up to $v_{2,c_h}$. Observe that $P_j$ has length $c_h-c_i+2=2s_j$, where $s_j=2(h-i)+1$.

The edge set of the snapshot $G_t$ is
\[
 E_t=
 \begin{cases}
 \{p_i,s_i,g_i\mid i\in[n]\}, & t\in[2M+1]\text{ and $t$ is odd},\\
 \{p_i,s_i\mid i\in[n]\}\cup\{g_i\mid i\in[n],\ w_i\notin f_j\}\cup E(P_j),
    & t=2j,\ j\in[M],\\
 \emptyset, & t=2M+2,\\
 E, & t=2M+3.
 \end{cases}
\]
Thus, in $G_{2j}$, the two endpoint gadgets lose their guard edges and
are joined by $P_j$. Each internal vertex of $P_j$ has no active
incident edges outside that path, and all vertices outside the gadgets
and the path are isolated. Figure~\ref{fig:grid} shows one such snapshot.
The final snapshot makes $U(\mathcal G_Q)=H$.

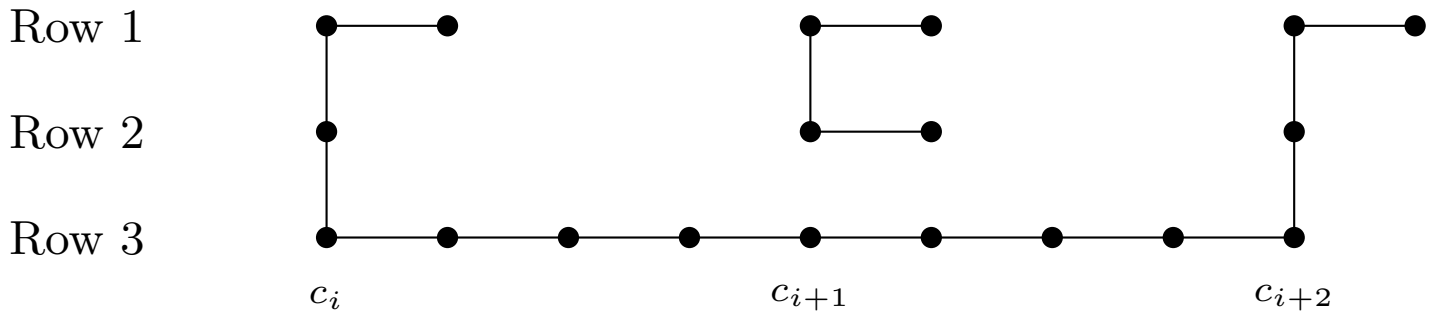
\begin{figure}[tb]
\centering
\setlength{\unitlength}{1mm}
\begin{picture}(106,25)
  \put(2,20){\makebox(14,0)[l]{\small Row 1}}
  \put(2,13){\makebox(14,0)[l]{\small Row 2}}
  \put(2,6){\makebox(14,0)[l]{\small Row 3}}
  \multiput(23,20)(32,0){3}{\line(1,0){8}}
  \multiput(23,13)(32,0){3}{\line(0,1){7}}
  \put(55,13){\line(1,0){8}}
  \multiput(23,6)(64,0){2}{\line(0,1){7}}
  \put(23,6){\line(1,0){64}}
  \multiput(23,6)(8,0){9}{\circle*{1.4}}
  \multiput(23,13)(32,0){3}{\circle*{1.4}}
  \put(63,13){\circle*{1.4}}
  \multiput(23,20)(32,0){3}{\circle*{1.4}}
  \multiput(31,20)(32,0){3}{\circle*{1.4}}
  \put(23,2){\makebox(0,0){\scriptsize $c_i$}}
  \put(55,2){\makebox(0,0){\scriptsize $c_{i+1}$}}
  \put(87,2){\makebox(0,0){\scriptsize $c_{i+2}$}}
\end{picture}
\caption{An event testing the edge $w_iw_{i+2}$, cropped to the three relevant gadgets. The middle gadget retains its horizontal guard edge in row two. Only the tested columns attach to the event path in row three. Isolated vertices are omitted.}
\label{fig:grid}
\end{figure}

\medskip
\noindent\textbf{Proof of correctness.}

\emph{The final snapshot.}
The empty snapshot $G_{2M+2}$ separates all earlier selections from
$G_{2M+3}$. The final snapshot requires at least $N/2=6n$ edges to cover its
$N$ vertices. The edges $v_{r,2a-1}v_{r,2a}$ for $r\in[3]$ and $a\in[2n]$
give a matching that attains this bound. The final snapshot therefore contributes exactly $6n$
to the optimum.

\emph{The main snapshots.}
For each $i\in[n]$, the leaf $v_{1,c_i+1}$ forces the period
$[1,2M+1]$ of $s_i$ to be selected. Whenever $g_i$ is active, $v_{2,c_i+1}$ is a
leaf and forces that period of $g_i$ to be selected. The edge $g_i$ is absent at precisely $\deg_Q(w_i)$ even times and is present at the first and
last main snapshots. It therefore has $\deg_Q(w_i)+1$ periods in the
main snapshots. Together these forced
periods cost
\[
 B=n+\sum_{i\in[n]}\bigl(\deg_Q(w_i)+1\bigr)=2n+2M.
\]
They cover $v_{1,c_i}$ and $v_{1,c_i+1}$ throughout the main snapshots
and cover $v_{2,c_i}$ and $v_{2,c_i+1}$ whenever $g_i$ is active.

By Lemma~\ref{lem:normal}, we assume that we select whole periods. Let $K\subseteq W$ be the set of vertices $w_i$ for which the period $[1,2M+1]$ of $p_i$ is selected. These periods cost $|K|$. Consider $G_{2j}$ for
$f_j=w_iw_h$. All internal vertices of $P_j$ must be covered by
edges of $P_j$. Before selecting any edges of $P_j$, the endpoint
$v_{2,c_i}$ is covered precisely when $w_i\in K$, and $v_{2,c_h}$
is covered precisely when $w_h\in K$.
Lemma~\ref{lem:even-path-grid} therefore gives a minimum cost of $s_j$
on $P_j$ if $K$ contains an endpoint of $f_j$, and $s_j+1$ otherwise.
No routing edge is active in an odd main snapshot, so each appearance
is a separate period and the choices on the different paths can be
made independently.

\emph{Equivalence of the budgets.}
Let $u_Q(K)$ be the number of edges of $Q$ with neither endpoint in
$K$. The minimum cost in the main snapshots is $\OPT_{\mathrm{main}}
 =B+\sum_{j=1}^M s_j+
   \min_{K\subseteq W}\bigl(|K|+u_Q(K)\bigr)$.
From any $K$, adding one endpoint of each uncovered edge gives a
vertex cover of $Q$ of size at most $|K|+u_Q(K)$. Conversely, a
minimum vertex cover has $u_Q(K)=0$. The minimum is thus $\tau(Q)$.
Adding the cost of the final snapshot gives
\[
 {\OPT(\mathcal G_Q)=8n+2M+\sum_{j=1}^M s_j+\tau(Q).}
\]
For a source budget $b$, we set the temporal budget to
$b'=8n+2M+\sum_{j=1}^M s_j+b$. By the above,
$\tau(Q)\le b$ if and only if $\mathcal G_Q$ admits a temporal edge cover sequence of cost at most $b'$. The construction has polynomial size. Membership in NP follows by checking each snapshot cover and counting its insertions.
%
\end{proof}

\section{Approximation}\label{sec:approx}

In this section, we provide results on approximating the minimum cost of a temporal edge cover sequence. First, we provide an $O(nT + L)$-time algorithm that gives a $2$-approximation. We extend this to show that there is an LP rounding algorithm with ratio $2-1/(2\ell)$, and we give a $(2-1/28)$-approximation when the underlying graph is a tree. 

\subsection{A linear-time 2-approximation on general graphs}

We compute a minimum local cover for each vertex and take their union. For $v\in V$, a \emph{local cover} is a set of periods of edges incident to $v$ whose intervals together contain every demand time in $D_v$. A locally optimal cover has minimum cardinality. If $D_v=\emptyset$, its unique minimum local cover is empty.

\begin{theorem}\label{thm:fast}
Given a temporal graph $\mathcal{G} = G_1, G_2, \dots, G_T$, we can find a temporal edge cover sequence of cost at most $2\OPT$ in $O(n T + \sum_{t \in [T]} \vert E_t \vert)$ time.
\end{theorem}

\begin{proof}
For each $v$, start with $S_v=\emptyset$. At the earliest time $t\in D_v$ still uncovered by $S_v$, select an incident period containing $t$ whose end time is latest. Repeat until every demand time is covered. To see that $S_v$ is minimum, consider an optimal local cover containing the greedy choices made so far. It contains a period covering $t$. Replacing that period by the greedy choice preserves coverage: earlier demand times are already covered and the greedy period extends at least as far to the right. Induction proves optimality.

Let $S=\bigcup_{v\in V}S_v$. These periods cover every demand and give a temporal edge cover sequence of cost $|S|$ by Lemma~\ref{lem:normal}. Projecting an optimal normalised cover onto the periods incident to $v$ gives a local cover of size at least $|S_v|$. Each optimal period occurs in exactly two such projections, one for each endpoint. Hence $|S|\le\sum_v |S_v|\le2\OPT$.

With the snapshots given by adjacency lists, a backwards scan labels each edge appearance with the end of its current period and records, at each non-isolated vertex, an incident period ending latest. For instance, after indexing the underlying edges, we keep for each edge its most recently visited time and the end of that period. The forward greedy scan then takes $O(T)$ time per vertex. Marking the selected periods and scanning the snapshots to output their union takes $O(nT+L)$ time overall.
\end{proof}

\subsection{LP rounding with ratio \texorpdfstring{$2-1/(2\ell)$}{2-1/(2l)}}

We now present an alternative approximation algorithm via a rounding approach to a linear programming formulation of this problem. We claim an approximation ratio of $2 - 1/(2\ell)$, where $\ell$ is the length of the longest active period. Here, using the idea outlined in Lemma \ref{lem:normal}, we treat this as the problem of finding the minimum number of active periods of the edges, rather than directly looking at the edges themselves.

Our linear programme has a variable for each active period, with a value of $1$ indicating the inclusion of said period in the cover, and $0$ exclusion. Our matrix, $A$, contains a row for each demand of each vertex, so a vertex $v$ with demands at times $1$, $2$, and $4$ would have three rows in $A$, each representing the covering constraint on the sum of all active periods incident to $v$ at that time.

The column for period $a$ has a one in row $D_{v,t}$ exactly when $a$ covers $(v,t)$, and zero otherwise. Let $\mathbf{1}$ denote an all-ones vector of the appropriate dimension. Choose an optimal basic solution $x$ to $\min \{\mathbf{1}^T x \mid A x \geq \mathbf{1}, x \geq 0\}$, and write $x_a$ for the coordinate of period $a$. Further, let $Z = \mathbf{1}^T x \leq \OPT$, and observe that $x_a \leq 1$, for every variable $x_a$.

\begin{theorem}\label{thm:lp}
Given a temporal graph $\mathcal{G} = G_1, G_2, \dots, G_T$, there exists a deterministic polynomial-time algorithm returning a cover of cost at most $2Z-\sum_a x_a^2$, and hence at most $(2-1/(2\ell))\OPT\le(2-1/(2T))\OPT$ when $\ell\ge1$.
\end{theorem}

\begin{proof}
If there are no active periods, the empty cover has cost zero.
Assume from now on that $\ell\ge1$. We fix a vertex $v$ and assign a
nonnegative weight $w_a$ to each period $a$ of an edge incident to $v$.
A local cover of $v$ is a set of these periods that covers its
demand times $D_v$. In the local LP, let $y$ be the vector of selection
variables for these periods, with one covering constraint for each
$t\in D_v$. With the demand times
at $v$ in increasing order, each column has consecutive ones. In any
subset of rows, alternating signs give column sums in $\{0,\pm1\}$, so
the Ghouila-Houri criterion~\cite{gh} gives total unimodularity. With
an integral right-hand side and bounds $0\le y\le1$, all vertices of
the local polytope are integral. The restriction of $x$ to the incident
periods is feasible. We can therefore choose an integral local cover
of weight at most $\sum_a w_a x_a$, where the sum is over the periods
incident to $v$. A direct implementation works backwards from the last
required time. At the earliest time of a suffix, minimise over
containing periods the sum of the period's weight and the optimal
cost of the suffix strictly beyond that period's end.

We process the vertices in an arbitrary order, maintaining an initially empty set $S$ of selected periods. When processing vertex $v$, we set the weight
of each incident period $a$ to
\[
 w_a=
 \begin{cases}
  0 & \text{if }a\in S,\\
  1 & \text{if }a\notin S\text{ and its other endpoint has been processed},\\
  1-x_a & \text{otherwise}.
 \end{cases}
\]
We add to $S$ a minimum-weight local cover of $v$. Observe that all demands are covered once this procedure terminates.

Now, we give period $a$ potential $2x_a-x_a^2$ before either endpoint is processed. After the first endpoint, its potential is one if purchased and $x_a$ otherwise. After both endpoints, its potential is its purchase indicator. At the current endpoint, let $y_a$ be one if its local cover selects
$a$ and zero otherwise. At the first endpoint the updated potential is
$x_a+(1-x_a)y_a$. At the second endpoint it is one for an already selected period and $y_a$ for an unselected period. In each case the coefficient of $y_a$ is exactly its local weight and substituting $y_a=x_a$ recovers the old potential. The weighted local-cover inequality therefore shows that total potential never increases. Its final value is $|S|$ and its initial value is $2Z-\sum_a x_a^2$.

Let $r$ be the number of demands and $q$ the size of the support of $x$. The supported columns are linearly independent: a dependence permits small perturbations in both directions preserving $Ax$ and nonnegativity, contradicting extremality. Thus $q\le r$. Let $s_a,z_a$ be the start and end of period $a$. Its column has
$2(z_a-s_a+1)$ ones, since it covers every time in $[s_a,z_a]$ at
both endpoints of its edge. Summing the rows gives
$r\le \sum_a 2(z_a-s_a+1)x_a\le 2\ell Z$.

By Cauchy--Schwarz, $\sum_a x_a^2\ge Z^2/q\ge Z/(2\ell)$. This gives the stated factor. The global LP, extraction of an optimal basic solution, and all local interval-cover computations take polynomial time.
\end{proof}

\subsection{A \texorpdfstring{$55/28$}{55/28}-approximation on temporal trees}\label{sec:treeapprox}

We now present a stronger approximation algorithm for the special case where the underlying graph is a tree. We root the tree at an arbitrary vertex $r$. The high-level idea is to split the tree up into a sequence of stars by alternating between odd and even layers, setting all vertices of one depth parity to be the centre of the stars, while those in the other act as leaf vertices.
Two equally small local covers of a child can leave different demands at the centre, since every period the child selects on its parent edge covers both vertices. We therefore try several local covers for the children and greedily complete each choice at the centre. We undertake this process for both odd and even layers as the centre of the stars, and return the cheaper cover.

Let $P_v$ be the periods of the parent edge of $v$ and $N_v$ the periods of its child edges, with $P_r=\emptyset$. We first assume that the periods in $P$ are pairwise disjoint, as they are when $P=P_v$. The following lemma bounds the average cost of a child's listed covers, crediting each parent-edge period shared with a given comparison cover.

\begin{lemma}\label{lem:local}
Let $D_v$ be the demand times at the vertex $v$ in the temporal graph $\mathcal{G}$, and let $P\cup N$ be its incident periods, partitioned into $P$ and $N$.
For a rational error tolerance $0<\eta\le1$, we can compute a list of $R$ local covers $F_1,\ldots,F_R$ such that, for every local cover $C$,
\begin{equation}\label{eq:local}
 \frac1R\sum_j\bigl(|F_j|-|F_j\cap C\cap P|\bigr)
 \le \tfrac67|C\cap P|+\tfrac{15}{14}|C\cap N|+\eta .
\end{equation}
The running time is polynomial in the explicit input size and $1/\eta$.
All vertices can use the same list length $R$.
\end{lemma}

\begin{proof}
First, we fix a distribution on local covers, and let $C$ be a random cover drawn from it. Write $\Pr$ and $\E$ for probability and expectation under this distribution, respectively. For each period $a\in P$, let $p_a=\Pr(a\in C)$, $I=\sum_{a\in P}p_a$, $L=\E|C\cap N|$, and $Q=\sum_{a\in P}p_a^2$.

Give period $a\in P$ weight $1-p_a$ and periods in $N$ weight one.
The weight of any fixed cover $F$ equals
$\E[|F|-|F\cap C\cap P|]$. The minimum weight $w^*$ has two bounds.
First, a cover sampled from the comparison distribution has expected
weight $I+L-Q$. Thus $w^*\le I+L-Q$. Second, buy all periods with
$p_a\ge 1/3$. Their total weight is at most $6Q$, since
$1-x\le 6x^2$ for $1/3\le x\le1$. At each remaining demand time
there is at most one available period of $P$, and its purchase probability
is below $1/3$. A comparison cover therefore covers that time with a
period of $N$ with probability at least $2/3$.

We cover the remaining demand times greedily using only $N$. At the first uncovered time, mark that time and choose a period of $N$ covering that time whose end is latest, noting that no interval of $N$ contains two marked times.
If $k$ times are marked, each comparison cover using $z$ intervals
of $N$ can cover at most $z$ marks with these intervals. Taking
expectations over $C$ gives $2k/3\le L$. This proves $w^*\le 6Q+3L/2$.
Taking the weighted average of the two bounds gives $w^*\le \tfrac67(I+L-Q)+\tfrac17(6Q+\tfrac32L) = \tfrac{6}{7} I+\tfrac{15}{14}L$. 

Next, we construct a single list valid against \emph{every} comparison cover. Let $m\ge1$ bound the number of eligible periods and set $M=26m$, $K=\lceil M^2/\eta\rceil$, $R=\lceil4K(m+1)/\eta\rceil$, $s=\log(1+1/K)$.
 
Initially, we give each local cover $C$ weight one. Before round $j$, let $Z_j$ denote the total weight of the covers. Normalising by $Z_j$ gives the distribution in that round, and we write $\E_j$ for expectation under it. Let $F_j$ be a minimum-weight local cover for the period weights $1-p_a$ and $1$ defined above, using the current probabilities $p_a$. For each comparison cover $C$, define
$d_j(C)=12|C\cap P|+15|C\cap N|+14|F_j\cap C\cap P|$, observing that $14|F_j|\le\E_j[d_j(C)]$.
We multiply each comparison cover's weight by $(1+1/K)^{-d_j(C)}$.
Since $0\le d_j(C)\le M$, the inequalities
$e^{-y}\le 1-y+y^2/2$ for $y\ge0$ and $\log z\le z-1$ imply $\log(Z_{j+1}/Z_j)\le -s\,\E_j[d_j(C)]+s^2M^2/2$.
For any fixed cover $C$, its final weight is
$\exp(-s\sum_j d_j(C))$, and $Z_1\le 2^m$.
Summing and rearranging these gives
$\frac1R\sum_{j\in[R]}\bigl(\E_j[d_j(C)]-d_j(C)\bigr)
 \le \frac{sM^2}{2}+\frac{m\log 2}{sR}$.
With the chosen $K$ and $R$, we have $1/(2K)\le s\le1/K$ and the
right-hand side is at most $\eta$.
Substituting $14|F_j|\le\E_j[d_j(C)]$ and dividing by 14 gives
\eqref{eq:local}, even with error $\eta/14$. Choosing $m$ uniformly
over the vertices gives a common $R$.

We now implement the rounds. The weight of each comparison cover factors over its selected periods, since $d_j$ is additive for fixed
$F_j$. The sum of these products over feasible covers can be evaluated by scanning periods in order of starting time. Keep the furthest end of any selected period, initially zero for time indices starting at one. For each period, we either skip it or select it, multiplying by its current factor and updating the furthest end in the latter case. We add the weights of histories reaching the same state. After processing all starts at time
$t$, we discard states with furthest end below $t$, if $t\in D_v$.
Restricting the calculation to selections containing $a$ and dividing by the unrestricted total gives $p_a$. The minimum-weight response uses the same states, adding purchase weights and minimising over histories. There are $T+1$ states per step. The rational factors are powers of $K/(K+1)$, with total exponent at most $26mR$ per cover.
Hence the weight sums, marginal probabilities and comparisons all have polynomial bit complexity.
\end{proof}

\begin{theorem}\label{thm:treeapprox}
Given a temporal graph $\mathcal{G}$ where $U(\mathcal{G})$ is a tree, \textsc{TECS} admits a
deterministic polynomial-time $55/28$-approximation.
\end{theorem}

\begin{proof}
At a high level, our approach is to partition the vertices of the rooted tree into stars. Within each star, we first choose local covers for the children. A period selected at a child on its edge to the centre can also cover demand times at the centre, so we add periods there only for the demands still uncovered. We run the algorithm twice, using even-depth vertices as centres in one run and odd-depth vertices as centres in the other, and return the
cheaper cover.

The root has depth zero, and each vertex has the opposite depth parity from its children. In a given run, let $A$ be the depth parity class processed first and let $A'=V\setminus A$ be the class of star centres. Each centre $c\in A'$ forms a star with all its children, which belong to $A$. Every non-root vertex in $A$ therefore belongs to its parent's star. If the root is in $A$, put it in a singleton group. A centre with no children also forms a singleton. Each group can use all periods on edges incident
to its vertices, including edges to other groups.

We use Lemma~\ref{lem:local} with $\eta=1/(56n)$ on the vertices of $A$. For each $v\in A$, let $F_{v,j}$ be the local cover at index
$j\in[R]$ in the list returned by Lemma~\ref{lem:local} for $v$. For a given index $j$, we select $F_{v,j}$ for each child $v$ in a group, then greedily cover the remaining demands of its centre with a minimum number of additional incident periods. For a singleton
root $v\in A$, use $F_{v,j}$ alone. Keep the cheapest candidate per
group and let $\mathcal C_A$ be the cover obtained by taking the
union over groups.

Now, we fix an optimal period set $C^*$ and let $C_v^*$ contain its periods incident to $v$. In the candidate with index $j$, a centre can cover its remaining demand times by buying its periods in $C_c^*$ that its children have not already bought. Every period in $F_{v,j}\cap C_v^*\cap P_v$ at a child $v$ therefore saves one unit in this comparison. The parent edges of different children are distinct. Summing group costs and bounding each minimum by its average over $j$ yields $\cost(\mathcal C_A)
 \le \sum_{c\in A'}|C_c^*|
   +\sum_{v\in A}\left(\tfrac67|C_v^*\cap P_v|
                   +\tfrac{15}{14}|C_v^*\cap N_v|+\eta\right)$.

Each period in $C^*$ has exactly one endpoint in $A'$, so the first sum is $\OPT$. Let $I_A$ count the periods in $C^*$ whose deeper endpoint
lies in $A$. Then $\cost(\mathcal C_A)\le \OPT+\tfrac67 I_A+\tfrac{15}{14}(\OPT-I_A)+n\eta$.

With the opposite parity, $I_A$ is replaced by $\OPT-I_A$.
Taking the cheaper answer gives cost at most $\left(1+\tfrac12\bigl(\tfrac67+\tfrac{15}{14}\bigr)\right)\OPT+n\eta
 =\tfrac{55}{28}\OPT+\tfrac1{56}$.

Both the output cost and $\OPT$ are integers. An integer strictly above
$55\OPT/28$ exceeds it by at least $1/28$, so the output cost is at
most $55\OPT/28$.
\end{proof}

\paragraph*{Exact pairs and triples.}
A centre with one or two children can instead be optimised jointly with them as follows. First, we scan all incident periods by starting time, with one furthest-end coordinate for each of the at most three vertices. Buying a period costs one and updates all incident group coordinates. Then, we check each non-isolated
vertex after all starts at that time. The $O((T+1)^3)$ states per step suffice as all earlier demands have already been checked. Replacing a group's candidate by this exact minimum preserves the global bound.

\subsection{Two further approximation bounds}

In this section, we briefly note two other interesting bounds.
First, if each period belongs to at most six retained demands, the demands left after adding all forced periods to the cover, we can use a \textsc{Set Cover} formulation with sets of size at most six to get an approximation ratio below $1.87$.
Second, we can find a $(2 - 1 / (\Delta_{U(\mathcal{G})} + 1))$-approximation in polynomial time via edge colourings, where $\Delta_{U(\mathcal{G})}$ denotes the maximum degree in the underlying graph.  

\begin{proposition}\label{prop:six-demands}
If each period occurs in at most six retained demands, there is a
polynomial-time approximation algorithm with a factor below $1.87$ for \textsc{TECS}.
\end{proposition}

\begin{proof}
We take the retained demands as the ground set, and use the unforced periods as the family of sets, with each unforced period representing a set covering at most six demands. 
The resulting unweighted Set Cover instance has an optimum of the same cardinality, and sets of size at most six. By applying the $6$-Set Cover algorithm of F\"urer and Yu~\cite{setcover} and restoring
the forced periods, we get the approximation.
\end{proof}

\begin{proposition}\label{prop:degree-approx}
Let $\Delta_{U(\mathcal{G})}$ denote the maximum degree of the underlying graph $U(\mathcal G)$. If $\Delta_{U(\mathcal{G})}\ge1$, there is a polynomial-time $(2-1/(\Delta_{U(\mathcal{G})}+1))$-approximation of the temporal edge cover sequence problem.
\end{proposition}

\begin{proof}
We first compute a proper edge colouring of $U(\mathcal G)$ with at most $\Delta_{U(\mathcal{G})} + 1$ colours by a constructive version of Vizing's theorem~\cite{edgecolour}. For each colour
class $M$, which forms a matching, we partition the vertices into the pairs matched by $M$ and the remaining singletons. We then cover the demands of each component in $M$ optimally using any incident periods, and take the union.

For completeness, observe that a component of size at most two can be solved by a sweep. The state records, for each vertex in the component, the largest ending time of any selected incident period seen so far, initially zero. At time $t$, we process the periods starting at $t$ one at a time. We either skip a period or pay one and update the recorded maximum at each of its endpoints.
Once all starts at $t$ have been processed, we discard a state if a
non-isolated vertex has a recorded end less than $t$.
Every period processed so far has started by $t$, so this test is
equivalent to covering the current demand. Keeping the cheapest history per state gives an exact dynamic programme with at most $(T+1)^2$ states.

To get the approximation ratio, we consider an arbitrary optimal global solution. If $z_M$ of its periods lie on edges in colour class $M$, projecting it onto the components in $M$ counts these periods once and all
others twice. The union computed for $M$ therefore costs at most
$2\OPT-z_M$. Since every optimal period belongs to one colour class,
some class has $z_M\ge \OPT/(\Delta_{U(\mathcal{G})}+1)$. Thus, by returning the cheapest union over all classes, we get the bound.
\end{proof}

\subsection{Limits of local approximation rules}

Finally, we show the limits of our local optimum-based approaches by constructing a family of graphs on which the approximation ratio of the algorithm in Theorem~\ref{thm:fast} tends to $2$, and where any solution introducing at most $b$ new periods, and deleting any number of old periods, has a strictly greater cost, for any given $b \geq 1$.

\begin{theorem}\label{thm:exchange}
For any integer $b\ge 1$, there are instances on which the union of
minimum local covers has an approximation ratio tending to two, and every feasible solution introducing between one and $b$ new periods has a strictly greater cost, even when arbitrarily many old periods may be deleted.
\end{theorem}

\begin{proof}
For $r\ge 2$, consider the $(r+1)$-regular bipartite graph $J$ on $n$ vertices with girth greater than $b$. Such graphs exist for arbitrary degree and girth~\cite{girth}. Hall's theorem gives a perfect matching in every positive-degree regular bipartite graph. Successive removal therefore decomposes $E(J)$ into perfect matchings $M_0,\ldots,M_r$.

Using the $n$ vertices of $J$ as the ordinary vertices of a temporal graph of lifetime $2r$, we introduce two hubs $h_0,h_1$, each with its own leaf and an always-active edge to that leaf, giving $n+4$ vertices in total. Both leaf periods are forced. The
remaining periods are as follows.

\begin{center}
\begin{tabular}{ll}
\toprule
Edge or edge set & Activation interval\\
\midrule
$h_{j} v$, each ordinary $v$, $1\le i\le r$, and $j = i \bmod 2$
    & $[2i-1,2i]$\\
$M_0$ & $[1,1]$\\
$M_i$, $1\le i<r$ & $[2i,2i+1]$\\
$M_r$ & $[2r,2r]$\\
\bottomrule
\end{tabular}
\end{center}
We call the ordinary-to-hub periods \emph{private}. At an ordinary vertex, covering all $2r$ snapshots with $r$ periods requires a tiling by length-two intervals. The first tile must be $[1,2]$, after which the second must be $[3,4]$, and so on. The private periods give the unique minimum local cover. At each hub the leaf edge spans the lifetime. Thus the union of minimum local covers has cost $B=nr+2$.

Let $\mathcal C$ be a cover containing $h$ matching periods, and let
$W$ be the set of their endpoints. Each vertex in $W$ requires at
least $r+1$ selected incident periods by the uniqueness just proved.
Every other ordinary vertex needs at least $r$. Summing over ordinary vertices counts private periods once and matching periods twice, so
\begin{equation}\label{eq:count}
       \cost(\mathcal C)\ge B+|W|-h .
\end{equation}
If $1\le h\le b$, the corresponding $h$ edges of $J$ form a nonempty
forest on $W$. Hence $|W|>h$, proving the strict increase.

For an arbitrary $h$, regularity gives $2h\le(r+1)|W|$. Using
\eqref{eq:count} and $|W|\le n$ gives
$\cost(\mathcal C)\ge 2+n(r+1)/2$. Selecting all matching periods and
the two leaf periods attains this bound. Thus the ratio is exactly
\[
      \frac{nr+2}{n(r+1)/2+2},
\]
which tends to two as $r$ grows.
\end{proof}

On this family each residual demand pairs a private period with a matching
period. Its auxiliary graph is bipartite, so a single bipartite vertex
cover computation recovers the exact optimum.

\section{Parameterised Complexity}\label{sec:param}

We now present our final set of results concerning fixed-parameter tractability for this problem. Observing that when the underlying graph is a path or a cycle, we can find a minimum-cost temporal edge cover sequence in polynomial time (Section~\ref{sec:path}), our main focus is on the parameter $k = \vert B \vert$ where $B$ is the set of \emph{branching vertices}, vertices of degree at least three in the underlying graph. We first show that the problem is $\Wone$-hard in $k$ alone, even when the underlying graph is a tree. In contrast, we give a fixed-parameter tractable algorithm with respect to each of the combined parameters $k+\ell$ and $k+\Delta$,  where $\ell$ is the length of the longest active period, and $\Delta$ is the maximum temporal degree, i.e., the maximum degree of any vertex in any snapshot $G_t$. Finally, we give a fixed-parameter tractable algorithm with respect to the combined parameter $T+\kappa$, where $T$ is the lifetime of the input temporal graph and $\kappa$ is the treewidth of the underlying graph. 

\subsection{\texorpdfstring{$\Wone$}{W[1]}-hardness for the number of branching vertices}

We reduce from \textsc{Multicoloured Clique}, which is $\Wone$-hard
parameterised by the number $p$ of colour classes~\cite{fellows}.
The input is a graph $H$ whose vertices are partitioned into $p$
colour classes. A clique containing one vertex of every colour exists exactly when we can choose one vertex of every colour without selecting a \emph{forbidden pair}, i.e., two non-adjacent vertices of different colours.

\begin{center}
\fbox{\parbox{0.9\textwidth}{
\textsc{Multicoloured Clique}\\[2pt]
\textbf{Input:} A graph $H$ and a partition of its vertex set into $p$ colour classes $V_1,\ldots,V_p$.\\
\textbf{Question:} Does $H$ contain a clique with exactly one vertex from each colour class?\\
\textbf{Parameter:} The number $p$ of colour classes.
}}
\end{center}

\begin{theorem}\label{thm:main}
\textsc{TECS} is W[1]-hard parameterised by the number $k$ of branching vertices, even if the underlying graph is a tree with radius 4.
\end{theorem}

\begin{proof}
Let $H$ be the given instance of \textsc{Multicoloured Clique} with $n$ vertices and with colour classes $V_1,\dots,V_p$, where $p\ge 3$. 
For convenience and simplicity of the presentation, we add to every colour class of $H$ isolated vertices until all colour classes have the same size~$n$; after this operation, the number of vertices in $H$ is inflated from $n$ to $pn$. 
Since $p\ge 3$, an isolated vertex never belongs to a multicoloured clique, so this vertex-inflated instance is equivalent to the initial instance. 
For every colour class $i$ we fix an order $V_i=\{u_{i,1},u_{i,2},\dots,u_{i,n}\}$ of its vertices. 
When a multicoloured clique chooses vertex $u_{i,x}$ of colour class $i$, we say that it chooses \textit{index $x$} of colour $i$. 
Two vertices of different colours that are \emph{not} adjacent in $H$ form a \emph{forbidden pair}. 

Note that a set containing one vertex of every colour is a clique if and only if it contains no forbidden pair. Let $q\ge 1$ be the number of forbidden pairs in $H$, and fix an arbitrary order $f_1,f_2,\dots,f_q$ of them. We always write a forbidden pair as
\[
f=\{u_{i,a},u_{j,b}\}\qquad\text{with } i<j,
\]
where the two colours of $f$ are $i<j$, and $a,b\in[n]$ are the indices of these two vertices of colour $i$ and $j$, respectively.

\subsubsection*{Idea of the reduction}
From an input instance $H$ of \textsc{Multicoloured Clique} with $p$ colour classes, we compute a suitably large budget value $h^{\ast}$ and construct a temporal graph $\mathcal{G}$ whose underlying graph $G=U(\mathcal{G})$ is a tree with radius 4 and a root $r$, and we prove that $H$ is a yes-instance of \textsc{Multicoloured Clique} if and only if $(\mathcal{G},h^{\ast})$ is a yes-instance of \textsc{TECS}. 
For every colour class $i$ of $H$, the tree $G$ contains the path $(r,w_i,v_i,h_i)$, and vertex $v_i$ represents colour $i$. 
Furthermore, multiple additional paths of length~$2$ are rooted at each $v_i$; 
the details (how many such paths there are, and in which snapshots their edges are present) follow in the construction below. 
The edge of each of these paths that
is incident to~$v_i$ is called a \emph{choice edge}; every choice edge at $v_i$ is
associated with one vertex $u_{i,x}$ of colour $i$ in~$H$. Hence, $G$ has exactly $p+1$ branching vertices, namely $r$ and $v_1,v_2,\ldots,v_p$.

Choosing vertex $u_{i,x}$ for a multicoloured clique of $H$ is represented in $\mathcal{G}$ by
selecting the active period of a choice edge at $v_i$ that is associated with $u_{i,x}$;
this active period covers $v_i$ during a long interval of snapshots. A temporal edge cover
sequence 
selects one choice edge for
every gap between two consecutive ``blocks'' of snapshots (here, every ``block'' corresponds to a \textit{forbidden pair}). Thus, over time, it may represent different vertices of
colour~$i$.

In the temporal graph $\mathcal{G}$, the odd snapshots serve only as \textit{separators}: none of the edges $rw_i$ and $w_iv_i$ is present in an odd snapshot, so that every use of such an edge in an even snapshot requires a new insertion. 
There are two types of \textit{even snapshots}, namely \textit{colour snapshots} and \textit{conflict snapshots}. Even snapshots are designed so that a temporal edge cover sequence needs one extra insertion in that snapshot, 
unless, in that snapshot, vertex $v_i$ (for a \textit{colour snapshot} of colour $i$), or one of $v_i$ and $v_j$ (for the \textit{conflict snapshot} of a pair of colours $i$ and $j$), is covered by a selected choice edge.
For a temporal edge cover sequence
within the budget, the \textit{colour snapshots} guarantee that the index in $\{1,\dots,n\}$ chosen
for a colour can \textit{never increase} from one block to the next (otherwise the cost of the temporal edge cover sequence increases). 
Furthermore, the \textit{conflict snapshots} guarantee that the two vertices of a forbidden pair are not both represented (otherwise the cost of the temporal edge cover sequence increases again), provided
that the indices of their two colours do not change in that block. 
Indices may still decrease without creating additional cost in the temporal edge cover sequence; this is handled by repeating the list of all forbidden pairs often enough: since every colour can decrease its index at most $n-1$ times within $\{1,\ldots,n\}$, at least one repetition contains no decrease at all. In that repetition no index changes, so the conflict snapshots guarantee that no forbidden pair is represented, i.e., the chosen vertices form a multicoloured clique in $H$.

\subsubsection*{Construction}
We now construct the instance $(\TG,h^*)$ of TECS. We first fix the \textit{blocks} and the \textit{even snapshots}, which determine the lifetime, then the underlying graph, and finally the snapshots in which every edge is present.

\paragraph*{Step 1: blocks.}
Let
\[
R=p(n-1)+1\qquad\text{and}\qquad M=qR .
\]
Consider the list of length $M$ obtained by writing the sequence $f_1,f_2,\dots,f_q$ exactly $R$ times one after the other:
\[
\underbrace{f_1,\dots,f_q}_{\text{1st repetition}},\ \underbrace{f_1,\dots,f_q}_{\text{2nd repetition}},\ \dots,\ \underbrace{f_1,\dots,f_q}_{R^{th}\text{ repetition}}.
\]
For $s\in[M]$, \emph{block $s$} is the $s^{th}$ entry of this list, that is, block $s$ is the forbidden pair
\[
f(s)=f_{((s-1)\bmod q)+1}.
\]
For $\rho\in[R]$, the $\rho^{th}$ repetition of sequence $f_1,f_2,\dots,f_q$ consists of the blocks $(\rho-1)q+1,\dots,\rho q$; it contains every forbidden pair exactly once. We say that block $s$ \emph{involves} the two colours of the vertices of $f(s)$ in $H$.

\paragraph*{Step 2: even snapshots and the lifetime.}
Let
\[
K=p(n+1)+1 .
\]
Every block consists of $K$ \emph{even snapshots}. An even snapshot is either a \emph{colour snapshot} $(i,y)$ of a colour $i\in[p]$, with $y\in[n+1]$, or the \emph{conflict snapshot} of the block. Every block contains, for every colour $i$, the $n+1$ colour snapshots $(i,1),\dots,(i,n+1)$, and exactly one conflict snapshot; indeed $p(n+1)+1=K$.

Let block $s$ be the forbidden pair $f(s)=\{u_{i,a},u_{j,b}\}$ with $i<j$. The $K$ even snapshots of block $s$ appear in the following order:
\begin{enumerate}[label=(\alph*)]
\item for every colour other than $i$ and $j$, in increasing order of colours: its colour snapshots $1,2,\dots,n+1$;
\item the colour snapshots $(i,1),\dots,(i,a)$;
\item the colour snapshots $(j,1),\dots,(j,b)$;
\item the conflict snapshot;
\item the colour snapshots $(i,a+1),\dots,(i,n+1)$;
\item the colour snapshots $(j,b+1),\dots,(j,n+1)$.
\end{enumerate}

We now give names to the even snapshots. The blocks are numbered $1,2,\dots,M$, and the
even snapshot
\[
  2\bigl((s-1)K+\gamma\bigr)\qquad (s\in[M],\ \gamma\in[K])
\]
is called the \emph{$\gamma^{th}$ even snapshot of block $s$}. Thus block~$1$ consists of the even
snapshots $2,4,\dots,2K$, block~$2$ of the even snapshots $2K+2,\dots,4K$, and so on;
the blocks together consist of the even snapshots $2,4,\dots,2d$, where $d=MK$. We set the lifetime to $T=2d+1$; the odd snapshots $1,3,\dots,2d+1$ lie before, between
and after the even snapshots, so that any two consecutive even snapshots
are separated by an odd snapshot.

\emph{Notation.} For a block $s$, a colour $i$ and $y\in[n+1]$, let $\gamma_s(i,y)\in[K]$
be the position of the colour snapshot $(i,y)$ in the order (a)--(f) of block $s$, and let
$\gamma_s(\conf)\in[K]$ be the position of the conflict snapshot of block $s$. Thus the colour
snapshot $(i,y)$ and the conflict snapshot of block $s$ are the snapshots
\[
  \theta_s(i,y)=2\bigl((s-1)K+\gamma_s(i,y)\bigr)
  \qquad\text{and}\qquad
  \theta_s(\conf)=2\bigl((s-1)K+\gamma_s(\conf)\bigr),
\]
respectively. Note that the positions depend on $s$, since the order (a)--(f) depends on
the forbidden pair $f(s)$. Every block $s$ has exactly one conflict snapshot, and the
forbidden pair of block $s$ is $f(s)=\{u_{i,a},u_{j,b}\}$; hence the colours $i,j$ and the
indices $a,b$ that are relevant for the conflict snapshot of block $s$ are determined by $s$,
and we do not write them in the notation $\theta_s(\conf)$.
The construction immediately gives the following properties, which are all we need about
the order of the even snapshots.

\begin{enumerate}[label=(P\arabic*)]
\item\label{P1} Every even snapshot of block $s$ takes place after every even snapshot of block $s-1$ and before every even snapshot of block $s+1$.
\item\label{P2} For every block $s$ and colour $i$: $\theta_s(i,1)<\theta_s(i,2)<\dots<\theta_s(i,n+1)$.
\item\label{P3} If $f(s)=\{u_{i,a},u_{j,b}\}$, then $\theta_s(i,a)<\theta_s(\conf)<\theta_s(i,a+1)$ and $\theta_s(j,b)<\theta_s(\conf)<\theta_s(j,b+1)$.
\end{enumerate}

\begin{proofexample}\label{ex:block}
Let $p=3$ and $n=2$, so $K=10$, and let block $1$ be the forbidden pair $\{u_{1,1},u_{2,2}\}$, i.e.\ $i=1,a=1$, $j=2,b=2$. Colour $3$ is not involved, so its colour snapshots come first. The even snapshots of block $1$ are:
\begin{center}
\small
\begin{tabular}{@{}lcccccccccc@{}}
\toprule
position $\gamma$ & 1 & 2 & 3 & 4 & 5 & 6 & 7 & 8 & 9 & 10\\
type & $(3,1)$ & $(3,2)$ & $(3,3)$ & $(1,1)$ & $(2,1)$ & $(2,2)$ & conflict & $(1,2)$ & $(1,3)$ & $(2,3)$\\
snapshot & 2 & 4 & 6 & 8 & 10 & 12 & 14 & 16 & 18 & 20\\
\bottomrule
\end{tabular}
\end{center}
For instance $\theta_1(1,1)=8$, $\theta_1(1,2)=16$ and $\theta_1(\conf)=14$. Block $2$ occupies the snapshots $22,24,\dots,40$.
\end{proofexample}

\paragraph*{Step 3: the underlying graph $G=U(\TG)$.}
The vertex set of $\TG$ consists of
\begin{itemize}
\item a root $r$;
\item for every colour $i\in[p]$, three vertices $w_i$, $v_i$ and $h_i$;
\item for every colour $i\in[p]$, every $s\in\{0,1,\dots,M\}$ and every $x\in[n]$, two vertices $a_{i,s,x}$ and $b_{i,s,x}$.
\end{itemize}
The underlying graph $U(\TG)$ has exactly the following edges:
\begin{itemize}
\item $rw_i$, $w_iv_i$ and $v_ih_i$ for every colour $i\in[p]$;
\item for every colour $i$, every $s\in\{0,\dots,M\}$ and every $x\in[n]$: the \emph{choice edge} $e(i,s,x)=v_ia_{i,s,x}$ and the \emph{pendant edge} $a_{i,s,x}b_{i,s,x}$.
\end{itemize}
The choice edge $e(i,s,x)$ represents the statement ``between block $s$ and block $s+1$, colour $i$ chooses the vertex $u_{i,x}$''. (Block $0$ and block $M+1$ do not exist; $e(i,0,x)$ refers to the time before block $1$ and $e(i,M,x)$ to the time after block $M$.)

$U(\TG)$ is a tree with radius 4. In fact, it consists of the paths $r,w_i,v_i,h_i$ for $i\in[p]$, which share only $r$, and the paths $v_i,a_{i,s,x},b_{i,s,x}$ attached at $v_i$. Every vertex lies within distance four of $r$, and two leaves $b_{i,s,x}$ on branches of different colours are eight edges apart. The tree therefore has radius four. 
Every $w_i$ and every $a_{i,s,x}$ has degree two, every $h_i$ and every $b_{i,s,x}$ has degree one, $r$ has degree $p$ and every $v_i$ has degree $2+n(M+1)\ge 3$. Hence the branching vertices are $v_1,\dots,v_p$ and the root $r$; in particular
\[
k= p+1 .
\]
Figure~\ref{fig:tree} shows the underlying tree graph $G=U(\TG)$.

\begin{figure}[t]
\centering
\begin{tikzpicture}[
  every node/.style={circle,draw,inner sep=1.2pt,minimum size=17pt,font=\scriptsize},
  br/.style={fill=gray!30}, x=1cm, y=1cm]
  \node[br] (r) at (0,0) {$r$};
  \node (w1) at (-3,-1.2) {$w_1$};
  \node[br] (v1) at (-3,-2.4) {$v_1$};
  \node (h1) at (-4.4,-2.4) {$h_1$};
  \node (a1) at (-4.2,-3.8) {\tiny$a_{1,0,1}$};
  \node (a2) at (-3,-3.8) {\tiny$a_{1,0,2}$};
  \node[draw=none] (dots1) at (-2.0,-3.8) {$\cdots$};
  \node (a3) at (-1.0,-3.8) {\tiny$a_{1,M,n}$};
  \node (b1) at (-4.2,-5.1) {\tiny$b_{1,0,1}$};
  \node (b2) at (-3,-5.1) {\tiny$b_{1,0,2}$};
  \node (b3) at (-1.0,-5.1) {\tiny$b_{1,M,n}$};
  \draw (r)--(w1)--(v1)--(h1);
  \draw (v1)--(a1)--(b1); \draw (v1)--(a2)--(b2); \draw (v1)--(a3)--(b3);
  \node (wp) at (3,-1.2) {$w_p$};
  \node[br] (vp) at (3,-2.4) {$v_p$};
  \node (hp) at (4.4,-2.4) {$h_p$};
  \node (c1) at (1.8,-3.8) {\tiny$a_{p,0,1}$};
  \node[draw=none] at (2.9,-3.8) {$\cdots$};
  \node (c3) at (4.0,-3.8) {\tiny$a_{p,M,n}$};
  \node (d1) at (1.8,-5.1) {\tiny$b_{p,0,1}$};
  \node (d3) at (4.0,-5.1) {\tiny$b_{p,M,n}$};
  \draw (r)--(wp)--(vp)--(hp);
  \draw (vp)--(c1)--(d1); \draw (vp)--(c3)--(d3);
  \node[draw=none] at (0,-1.6) {$\cdots$};
\end{tikzpicture}
\caption{The underlying tree $U(\TG)$. The grey vertices $r,v_1,\dots,v_p$ are precisely the branching vertices. The edges $v_ia_{i,s,x}$ are the choice edges.}
\label{fig:tree}
\end{figure}
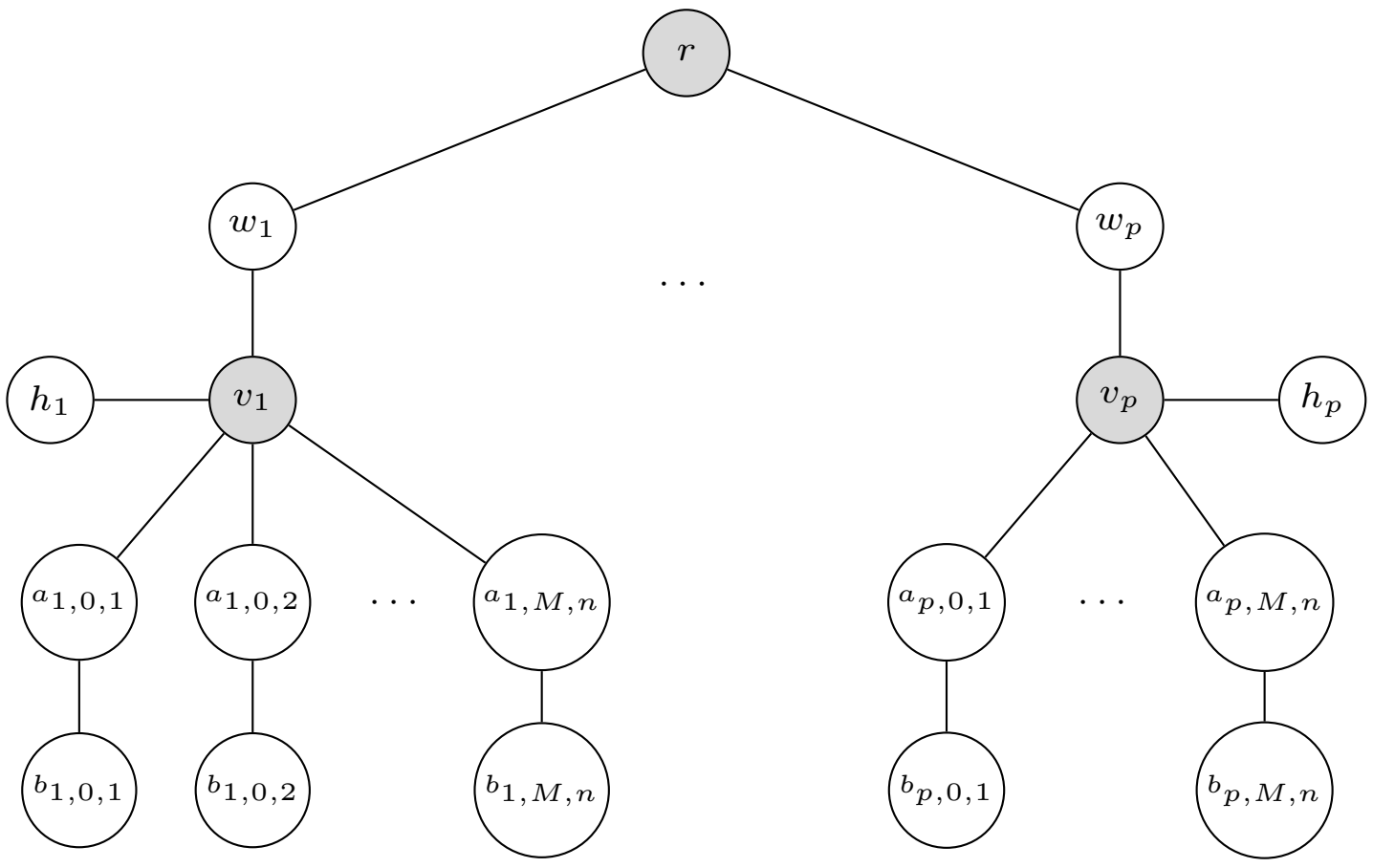

\paragraph*{Step 4: the snapshots in which an edge is present.}
For a choice edge $e(i,s,x)$ we define two snapshots:
\[
\Start(i,s,x)=\begin{cases}1 & \text{if } s=0,\\ \theta_s(i,x+1) & \text{if } s\ge 1,\end{cases}
\qquad
\End(i,s,x)=\begin{cases}\theta_{s+1}(i,x) & \text{if } s\le M-1,\\ T & \text{if } s=M.\end{cases}
\]
In words: the choice edge $e(i,s,x)$ appears at the colour snapshot $(i,x+1)$ of block $s$ and disappears after the colour snapshot $(i,x)$ of block $s+1$. By~\ref{P1}, $\Start(i,s,x)\le\End(i,s,x)$. For instance, in the example above, $e(1,0,1)$ is present in the snapshots $1,\dots,8$ (it ends at $\theta_1(1,1)=8$), and $e(1,1,1)$ is present from snapshot $\theta_1(1,2)=16$ until snapshot $\theta_2(1,1)$.

The edges of $U(\TG)$ are present in the following snapshots, and in no other snapshot:

\begin{center}
\renewcommand{\arraystretch}{1.25}
\begin{tabularx}{\linewidth}{@{}p{3.6cm}X@{}}
\toprule
edge & present in snapshot $t$ if and only if \\
\midrule
$a_{i,s,x}b_{i,s,x}$ & $t\in[1,T]$ (every snapshot) \\
$v_ih_i$ & $t$ is odd \\
$w_iv_i$ & $t$ is even \\
$rw_i$ & $t=\theta_s(i,y)$ for some block $s$ and some $y\in[n+1]$ (a colour snapshot of colour $i$), \newline or $t=\theta_s(\conf)$ for a block $s$ that involves colour $i$ \\
$e(i,s,x)=v_ia_{i,s,x}$ & $\Start(i,s,x)\le t\le\End(i,s,x)$ \\
\bottomrule
\end{tabularx}
\end{center}

Every edge of $U(\TG)$ is present in at least one snapshot, so $U(\TG)$ is indeed the underlying graph described in Step~3. Consequently:
\begin{itemize}
\item $a_{i,s,x}b_{i,s,x}$ has the single active period 
$[1,T]$; it is forced, since $b_{i,s,x}$ is a leaf.
\item $v_ih_i$ has one active period $[t,t]$ for every odd $t$, i.e.\ $d+1$ active periods; all of them are forced, since $h_i$ is a leaf.
\item $w_iv_i$ and $rw_i$ have only active periods consisting of a single even snapshot.
\item Every choice edge $e(i,s,x)$ has exactly one active period, namely $[\Start(i,s,x),\End(i,s,x)]$.
\end{itemize}
Since every choice edge has exactly one active period, we say that a choice edge is \emph{selected} if its active period is selected, and that a selected choice edge $e(i,s,x)$ \emph{covers $v_i$ in snapshot $t$} if $\Start(i,s,x)\le t\le \End(i,s,x)$. Note that many choice edges can be present in the same snapshot; for example, all $n$ choice edges $e(i,s,1),\dots,e(i,s,n)$ are present in every snapshot between block $s$ and block $s+1$.

\paragraph*{The budget.}
Let $N=pn(M+1)$ be the number of choice edges (which equals the number of pendant edges). We set
\[
h^*=N+p(d+1)+pd+p(M+1).
\]
This finishes the construction of the instance $(\TG,h^*)$.

\paragraph*{The role of the blocks.}
The constructed instance of TECS consists only of the temporal graph $\TG=G_1,\dots,G_T$ and the integer $h^*$; the blocks, and the names colour snapshot and conflict snapshot, are \emph{not} part of it, and no rule of TECS refers to them. They are used for two purposes only:
\begin{enumerate}[label=(\roman*)]
\item \emph{In the construction}, they give names to even snapshots, so that we can say in Step~4 in which snapshots the edges $rw_i$ and the choice edges are present (via the snapshots $\theta_s(i,y)$ and $\theta_s(\conf)$).
\item \emph{In the proof of correctness}, they serve as a tool to analyse an \emph{arbitrary given} temporal edge cover sequence: whether an even snapshot is ``good'' or ``bad'' (defined below) is a property of the set of choice edges selected by that sequence, and Claim~\ref{cl:cost} shows that it determines how many edges the sequence has to insert in that snapshot.
\end{enumerate}
In particular, the reduction does not compute a solution of the constructed instance (which is a computationally hard problem); it only constructs the instance, in polynomial time, and the correctness proof shows that the instance has a solution of cost at most $h^*$ if and only if $H$ has a multicoloured clique.

\begin{figure}[!t]
\centering
\begin{tikzpicture}[x=1.27cm,y=0.62cm,
  bar/.style={line width=2.2pt},
  lab/.style={font=\scriptsize},
  elab/.style={font=\tiny,above=1pt},
  fail/.style={red,font=\Large\bfseries}]
  \foreach \x/\l in {1/{(i,1)},2/{(j,1)},3/{(j,2)},5/{(i,2)},6/{(i,3)},7/{(j,3)}}{
    \draw[gray!45] (\x,0.7) -- (\x,-11.4);
    \node[lab] at (\x,1.25) {$\l$};
  }
  \draw[blue!70,dashed,thick] (4,0.7) -- (4,-11.4);
  \node[lab,blue!70!black] at (4,1.25) {conflict};
  \draw[decorate,decoration={brace,amplitude=5pt}] (0.6,1.9) -- (7.4,1.9)
     node[midway,above=5pt,lab] {block $s$ (even snapshots of the other colours omitted)};
  \node[lab,gray,anchor=west] at (-0.05,-11.9) {$\leftarrow$ from block $s-1$};
  \node[lab,gray,anchor=east] at (8.3,-11.9) {to block $s+1$ $\rightarrow$};

  \node[anchor=west,font=\small,fill=white,inner sep=1pt] at (-2.35,0) {\textbf{(a)} both colours choose the forbidden pair};
  \node[anchor=east,lab] at (-0.1,-1.2) {colour $i$ chooses $u_{i,1}$};
  \node[anchor=east,lab] at (-0.1,-2.4) {colour $j$ chooses $u_{j,2}$};
  \draw[bar,-{Bar[width=7pt]}] (-0.05,-1.2) -- node[elab]{$e(i,s{-}1,1)$} (1,-1.2);
  \draw[bar,{Bar[width=7pt]}-] (5,-1.2) -- node[elab]{$e(i,s,1)$} (8.3,-1.2);
  \draw[bar,-{Bar[width=7pt]}] (-0.05,-2.4) -- node[elab]{$e(j,s{-}1,2)$} (3,-2.4);
  \draw[bar,{Bar[width=7pt]}-] (7,-2.4) -- node[elab]{$e(j,s,2)$} (8.3,-2.4);
  \node[fail] at (4,-1.2) {$\times$};
  \node[fail] at (4,-2.4) {$\times$};

  \node[anchor=west,font=\small,fill=white,inner sep=1pt] at (-2.35,-4.0) {\textbf{(b)} colour $i$ chooses a different vertex};
  \node[anchor=east,lab] at (-0.1,-5.2) {colour $i$ chooses $u_{i,2}$};
  \node[anchor=east,lab] at (-0.1,-6.4) {colour $j$ chooses $u_{j,2}$};
  \draw[bar,-{Bar[width=7pt]}] (-0.05,-5.2) -- node[elab]{$e(i,s{-}1,2)$} (5,-5.2);
  \draw[bar,{Bar[width=7pt]}-] (6,-5.2) -- node[elab]{$e(i,s,2)$} (8.3,-5.2);
  \draw[bar,-{Bar[width=7pt]}] (-0.05,-6.4) -- node[elab]{$e(j,s{-}1,2)$} (3,-6.4);
  \draw[bar,{Bar[width=7pt]}-] (7,-6.4) -- node[elab]{$e(j,s,2)$} (8.3,-6.4);

  \node[anchor=west,font=\small,fill=white,inner sep=1pt] at (-2.35,-8.0) {\textbf{(c)} colour $i$ increases its index};
  \node[anchor=east,lab] at (-0.1,-9.2) {colour $i$: $u_{i,1}$, then $u_{i,2}$};
  \node[anchor=east,lab] at (-0.1,-10.4) {colour $j$ chooses $u_{j,1}$};
  \draw[bar,-{Bar[width=7pt]}] (-0.05,-9.2) -- node[elab]{$e(i,s{-}1,1)$} (1,-9.2);
  \draw[bar,{Bar[width=7pt]}-] (6,-9.2) -- node[elab]{$e(i,s,2)$} (8.3,-9.2);
  \draw[bar,-{Bar[width=7pt]}] (-0.05,-10.4) -- node[elab]{$e(j,s{-}1,1)$} (2,-10.4);
  \draw[bar,{Bar[width=7pt]}-] (3,-10.4) -- node[elab]{$e(j,s,1)$} (8.3,-10.4);
  \node[fail] at (5,-9.2) {$\times$};
\end{tikzpicture}
\caption{One block $s$ whose forbidden pair is $\{u_{i,1},u_{j,2}\}$, for $n=2$ (so $a=1$ and $b=2$). The columns are the even snapshots of block $s$ that involve colours $i$ and $j$, in the order of Step~2; the even snapshots of the other colours come earlier in the block and are omitted. (For $s=1$, $i=1$ and $j=2$ this is the block of Example~\ref{ex:block}, and these are the snapshots $8,10,12,14,16,18,20$.) Each bar is the active period of a selected choice edge; it covers $v_i$ (respectively $v_j$) in every snapshot it spans. A bar that reaches the left or right border continues into the neighbouring block, and a bar ending (or starting) at a column ends (or starts) exactly in that snapshot. The active period of every choice edge $e(i,s,x)$ starts in block $s$ and ends in block $s+1$ (for $s=0$ it starts at snapshot $1$, and for $s=M$ it ends at snapshot $T$). A red cross marks an even snapshot that the corresponding colour does not cover.
\textbf{(a)} Colour $i$ selects the choice edges $e(i,s-1,1)$ and $e(i,s,1)$, which are both associated with $u_{i,1}$, and colour $j$ selects the choice edges $e(j,s-1,2)$ and $e(j,s,2)$, which are both associated with $u_{j,2}$, where $\{u_{i,1},u_{j,2}\}$ is the forbidden pair of block $s$. Then all colour snapshots of colours $i$ and $j$ in block $s$ are good for this selection, but in the conflict snapshot neither $v_i$ nor $v_j$ is covered, so the conflict snapshot is bad for this selection (Claim~\ref{cl:test}).
\textbf{(b)} Colour $i$ selects instead the choice edges $e(i,s-1,2)$ and $e(i,s,2)$, which are both associated with $u_{i,2}$, and colour $j$ selects the same choice edges as in~(a). The pair $\{u_{i,2},u_{j,2}\}$ is not the forbidden pair of block $s$, and $e(i,s-1,2)$ is still present at the conflict snapshot, so the conflict snapshot is good for this selection.
\textbf{(c)} Colour~$i$ selects the choice edge $e(i,s-1,1)$, which is associated with $u_{i,1}$, and the choice edge $e(i,s,2)$, which is associated with $u_{i,2}$, i.e., with a vertex of colour $i$ with a \textit{larger} index. Then the colour snapshot $(i,2)$ lies between the two active periods, and thus it is \textit{bad} for this selection. Therefore, for every colour $i$, the index of a selected choice edge can never increase between two blocks without making the snapshot bad. On the other hand, as colour $j$ selects (in Figure~\ref{fig:block}(c)) the choice edges $e(j,s-1,1)$ and $e(j,s,1)$, which are both associated with $u_{j,1}$, the conflict snapshot is covered by $e(j,s,1)$.}
\label{fig:block}
\end{figure}
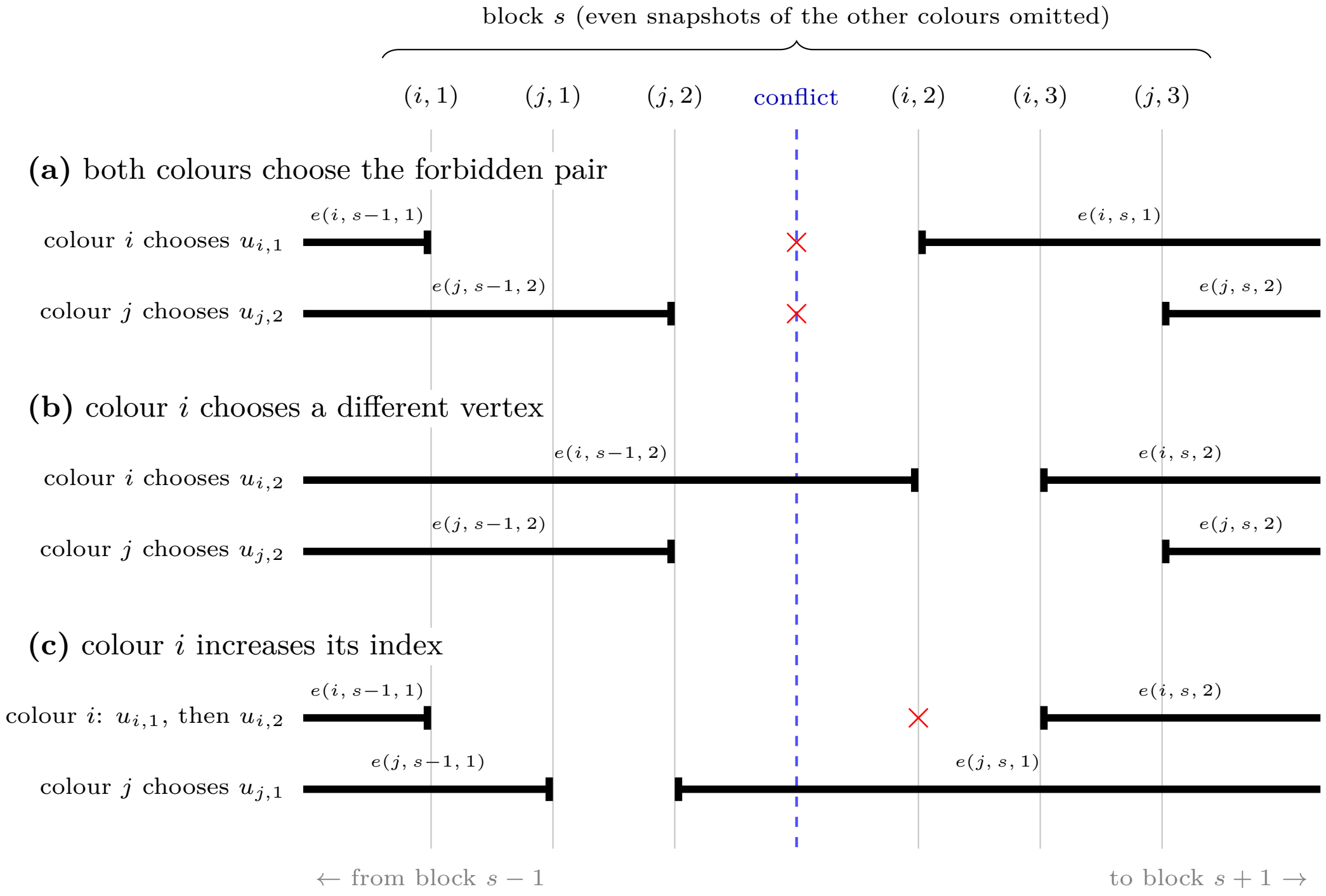

\subsubsection*{Good and bad snapshots}
For a given set $X$ of choice edges (the selected ones), we classify the even snapshots as ``good'' and ``bad'', as follows (see Figure~\ref{fig:block} for an illustration):
\begin{itemize}
\item the colour snapshot $(i,y)$ of block $s$ is \emph{good} (for $X$) if some choice edge of colour $i$ in $X$ covers $v_i$ in snapshot $\theta_s(i,y)$;
\item the conflict snapshot of block $s$, where $f(s)=\{u_{i,a},u_{j,b}\}$, is \emph{good} (for $X$) if some choice edge of colour $i$ in $X$ covers $v_i$, or some choice edge of colour $j$ in $X$ covers $v_j$, in snapshot $\theta_s(\conf)$.
\end{itemize}
An even snapshot is \emph{bad} for a selection $X$ if it is not good; odd snapshots are neither good nor bad. A bad snapshot is still covered by the temporal edge cover sequence; by Claim~\ref{cl:cost} it only requires one more insertion. Let $\bad(X)$ denote the number of bad snapshots. Note that adding choice edges to $X$ never makes a good snapshot bad.

\begin{proofclaim}\label{cl:cost}
For every set $X$ of choice edges, the minimum cost of a temporal edge cover sequence of $\TG$ whose selected choice edges are exactly $X$ is
\[
N+p(d+1)+pd+|X|+\bad(X).
\]
\end{proofclaim}
\begin{claimproof}
By Lemma~\ref{lem:normal} we consider selections of active periods. The $N=pn(M+1)$ active periods of the pendant edges and the $p(d+1)$ active periods of the edges $v_ih_i$ are forced and are therefore selected; the choice edges contribute $|X|$ in total. It remains to count the selected active periods of the edges $rw_i$ and $w_iv_i$. All of them consist of a single even snapshot, so we can count them snapshot by snapshot.

\emph{Odd snapshots.} In an odd snapshot no edge $rw_i$ or $w_iv_i$ is present, so $r$ and all $w_i$ are isolated. The non-isolated vertices are the $v_i$, $h_i$, $a_{i,s,x}$, $b_{i,s,x}$, and they are covered by the forced active periods of $v_ih_i$ and of the pendant edges. No further active period is needed.

\emph{Even snapshots.} Consider an even snapshot $t$; it is a colour snapshot or a conflict snapshot. The vertices $a_{i,s,x},b_{i,s,x}$ are covered by the pendant edges, and every $h_i$ is isolated. The root $r$ is not isolated (at least one edge $rw_i$ is present, by the table), every $w_i$ is not isolated (the edge $w_iv_i$ is present) and every $v_i$ is not isolated. The edge $v_ih_i$ is absent, so $v_i$ can only be covered by $w_iv_i$ or by a selected choice edge. Let $R_t$ be the set of edges of the form $rw_i$ or $w_iv_i$ that are present in $t$. We show that the minimum number of edges of $R_t$ that must be selected in $t$ is $p$ if $t$ is good, and $p+1$ if $t$ is bad.

Every $w_i$ must be covered by an edge of $R_t$ incident to $w_i$, and no edge of $R_t$ is incident to two different vertices $w_i,w_j$. Hence at least $p$ edges of $R_t$ are needed. Suppose exactly $p$ edges are selected. Then every $w_i$ is incident to exactly one of them. Since $r$ must be covered, one of them is $rw_i$ for some colour $i$; this edge is present in $t$, so (by the table) $i$ is the colour of the colour snapshot $t$, or one of the two colours of the forbidden pair of the conflict snapshot $t$. As $w_iv_i$ is not selected, $v_i$ must be covered in $t$ by a choice edge of $X$; thus $t$ is good. Conversely, if $t$ is good because a choice edge of colour $i$ in $X$ covers $v_i$ in $t$, then selecting $rw_i$ and $w_jv_j$ for all colours $j\ne i$ covers all vertices with $p$ edges. If $t$ is bad, then selecting $w_jv_j$ for all colours $j$ together with one edge $rw_i$ present in $t$ covers all vertices with $p+1$ edges.

There are $d$ even snapshots. Summing up gives exactly $N+p(d+1)+|X|+pd+\bad(X)$.
\end{claimproof}

\begin{proofclaim}\label{cl:repair}
For every set $X$ of choice edges there is a set $X'\supseteq X$ of choice edges with $\bad(X')=0$ and $|X'|\le|X|+\bad(X)$.
\end{proofclaim}
\begin{claimproof}
It suffices to show that every bad snapshot can be made good by adding one choice edge, since adding choice edges never makes a good snapshot bad. Consider block $s$.
\begin{itemize}[leftmargin=*]
\item The colour snapshot $(i,y)$ with $y\le n$ is good if $e(i,s-1,y)$ is selected: $\End(i,s-1,y)=\theta_s(i,y)$ and $\Start(i,s-1,y)<\theta_s(i,y)$ by~\ref{P1}.
\item The colour snapshot $(i,n+1)$ is good if $e(i,s,n)$ is selected: $\Start(i,s,n)=\theta_s(i,n+1)$ and $\End(i,s,n)>\theta_s(i,n+1)$ by~\ref{P1}.
\item Let $f(s)=\{u_{i,a},u_{j,b}\}$. If $a<n$, then $e(i,s-1,n)$ covers $v_i$ in $\theta_s(\conf)$, because $\End(i,s-1,n)=\theta_s(i,n)\ge\theta_s(i,a+1)>\theta_s(\conf)$ by~\ref{P2} and~\ref{P3}. If $a=n$, then $e(i,s,1)$ covers $v_i$ in $\theta_s(\conf)$, because $\Start(i,s,1)=\theta_s(i,2)\le\theta_s(i,n)=\theta_s(i,a)<\theta_s(\conf)$, using $n\ge2$.
\end{itemize}
\end{claimproof}

By Claims~\ref{cl:cost} and~\ref{cl:repair}, and since $h^*=N+p(d+1)+pd+p(M+1)$, we obtain:

\begin{proofclaim}\label{cl:equiv}
$(\TG,h^*)$ is a yes-instance of TECS if and only if there is a set $X$ of choice edges with $\bad(X)=0$ and $|X|\le p(M+1)$.
\end{proofclaim}
\begin{claimproof}
If such an $X$ exists, Claim~\ref{cl:cost} gives a temporal edge cover sequence of cost at most $h^*$. Conversely, if there is a temporal edge cover sequence of cost at most $h^*$, let $X$ be its set of selected choice edges; by Claim~\ref{cl:cost}, $|X|+\bad(X)\le p(M+1)$, and Claim~\ref{cl:repair} turns $X$ into a set $X'$ with $\bad(X')=0$ and $|X'|\le p(M+1)$.
\end{claimproof}

We also need the following simple observation about which choice edges are present during a block.

\begin{proofclaim}\label{cl:present}
Let $s\in[M]$ and let $i$ be a colour. In every snapshot $t$ with $\theta_s(i,1)\le t\le\theta_s(i,n+1)$, the only choice edges of colour $i$ that can be present are the choice edges $e(i,s-1,\cdot)$ and $e(i,s,\cdot)$.
\end{proofclaim}
\begin{claimproof}
A choice edge $e(i,s',x)$ is present only from $\Start(i,s',x)$ to $\End(i,s',x)$. If $s'\le s-2$, then $\End(i,s',x)=\theta_{s'+1}(i,x)$ lies in block $s'+1\le s-1$, hence before $\theta_s(i,1)$ by~\ref{P1}. If $s'\ge s+1$, then $\Start(i,s',x)=\theta_{s'}(i,x+1)$ lies in block $s'\ge s+1$, hence after $\theta_s(i,n+1)$.
\end{claimproof}

We now prove that $H$ has a multicoloured clique if and only if $(\TG,h^*)$ is a yes-instance of TECS.

\subsubsection*{($\Rightarrow$) A multicoloured clique yields a cheap temporal edge cover sequence}

Assume that $H$ has a clique $\{u_{1,x_1},u_{2,x_2},\dots,u_{p,x_p}\}$ with one vertex of every colour. Let
\[
X=\{\,e(i,s,x_i)\ :\ i\in[p],\ s\in\{0,1,\dots,M\}\,\},
\]
that is, every colour $i$ always chooses its clique vertex $u_{i,x_i}$. Then $|X|=p(M+1)$. By Claim~\ref{cl:equiv} it suffices to show that every even snapshot is good. Fix a block $s\in[M]$ and a colour $i$, and recall that $e(i,s-1,x_i)$ is present up to and including $\theta_s(i,x_i)$ and starts before block $s$, while $e(i,s,x_i)$ is present from $\theta_s(i,x_i+1)$ on and ends after block $s$ (by~\ref{P1}).

\emph{Colour snapshots.} Let $y\in[n+1]$. If $y\le x_i$, then $\theta_s(i,y)\le\theta_s(i,x_i)$ by~\ref{P2}, so $e(i,s-1,x_i)$ covers $v_i$ in $\theta_s(i,y)$. If $y\ge x_i+1$, then $\theta_s(i,y)\ge\theta_s(i,x_i+1)$, so $e(i,s,x_i)$ covers $v_i$ in $\theta_s(i,y)$. Hence every colour snapshot is good.

\emph{Conflict snapshots.} Let $f(s)=\{u_{i,a},u_{j,b}\}$. Since the clique contains no forbidden pair, $x_i\ne a$ or $x_j\ne b$; by symmetry assume $x_i\ne a$. If $x_i>a$, then $x_i\ge a+1$ and $\theta_s(\conf)<\theta_s(i,a+1)\le\theta_s(i,x_i)$ by~\ref{P3} and~\ref{P2}, so $e(i,s-1,x_i)$ covers $v_i$ in $\theta_s(\conf)$. If $x_i<a$, then $x_i+1\le a$ and $\theta_s(i,x_i+1)\le\theta_s(i,a)<\theta_s(\conf)$, so $e(i,s,x_i)$ covers $v_i$ in $\theta_s(\conf)$. Hence every conflict snapshot is good.

Thus $\bad(X)=0$ and $|X|=p(M+1)$, and $(\TG,h^*)$ is a yes-instance by Claim~\ref{cl:equiv}.

\subsubsection*{($\Leftarrow$) A cheap temporal edge cover sequence yields a multicoloured clique}

Assume that $(\TG,h^*)$ is a yes-instance. By Claim~\ref{cl:equiv} there is a set $X$ of choice edges with $\bad(X)=0$ and $|X|\le p(M+1)$.

\begin{proofclaim}\label{cl:one}
For every colour $i$ and every $s\in\{0,1,\dots,M\}$, the set $X$ contains exactly one choice edge of the form $e(i,s,\cdot)$.
\end{proofclaim}
\begin{claimproof}
We assign to every pair $(i,s)$ a colour snapshot that can only be made good by a choice edge $e(i,s,\cdot)$:
\begin{itemize}[leftmargin=*]
\item for $s=0$: the colour snapshot $(i,1)$ of block $1$. By Claim~\ref{cl:present}, only $e(i,0,\cdot)$ and $e(i,1,\cdot)$ can be present there, and $e(i,1,y)$ starts at $\theta_1(i,y+1)>\theta_1(i,1)$ by~\ref{P2}.
\item for $s\ge1$: the colour snapshot $(i,n+1)$ of block $s$. By Claim~\ref{cl:present}, only $e(i,s-1,\cdot)$ and $e(i,s,\cdot)$ can be present there, and $e(i,s-1,x)$ ends at $\theta_s(i,x)<\theta_s(i,n+1)$ since $x\le n$.
\end{itemize}
These $p(M+1)$ colour snapshots are pairwise distinct (for $s=0$ and $s=1$ they are the different colour snapshots $(i,1)$ and $(i,n+1)$ of block $1$). Since all of them are good, $X$ contains at least one choice edge $e(i,s,\cdot)$ for every pair $(i,s)$. As $|X|\le p(M+1)$, it contains exactly one.
\end{claimproof}

For every colour $i$ and $s\in\{0,\dots,M\}$, let $x_{s,i}\in[n]$ be the index such that $e(i,s,x_{s,i})\in X$ (well defined by Claim~\ref{cl:one}). We interpret $x_{s,i}$ as the vertex $u_{i,x_{s,i}}$ chosen by colour $i$ between block $s$ and block $s+1$.

\begin{proofclaim}\label{cl:mono}
For every colour $i$ and every block $s\in[M]$ we have $x_{s,i}\le x_{s-1,i}$.
\end{proofclaim}
\begin{claimproof}
Let $x=x_{s-1,i}$ and $y=x_{s,i}$, and assume for contradiction $y>x$. Consider the colour snapshot $(i,x+1)$ of block $s$. By Claim~\ref{cl:present} and Claim~\ref{cl:one}, the only choice edges of colour $i$ in $X$ that can cover $v_i$ in $\theta_s(i,x+1)$ are $e(i,s-1,x)$ and $e(i,s,y)$. But $e(i,s-1,x)$ ends at $\theta_s(i,x)<\theta_s(i,x+1)$, and $e(i,s,y)$ starts at $\theta_s(i,y+1)>\theta_s(i,x+1)$ since $y+1>x+1$ (by~\ref{P2}). So this colour snapshot is bad (see Figure~\ref{fig:block}(c)), a contradiction to $\bad(X)=0$.
\end{claimproof}

\begin{proofclaim}\label{cl:test}
Let block $s$ be the forbidden pair $f(s)=\{u_{i,a},u_{j,b}\}$, and assume $x_{s-1,i}=x_{s,i}$ and $x_{s-1,j}=x_{s,j}$. Then it is not the case that $x_{s,i}=a$ and $x_{s,j}=b$.
\end{proofclaim}
\begin{claimproof}
Assume for contradiction $x_{s-1,i}=x_{s,i}=a$ and $x_{s-1,j}=x_{s,j}=b$. By Claim~\ref{cl:present} and Claim~\ref{cl:one}, the only choice edges of colour $i$ in $X$ that can cover $v_i$ in $\theta_s(\conf)$ are $e(i,s-1,a)$, which ends at $\theta_s(i,a)<\theta_s(\conf)$, and $e(i,s,a)$, which starts at $\theta_s(i,a+1)>\theta_s(\conf)$ (by~\ref{P3}). So $v_i$ is not covered by $X$ in $\theta_s(\conf)$, and by the same argument with $b$ and~\ref{P3}, $v_j$ is not covered either. Hence the conflict snapshot of block $s$ is bad (see Figure~\ref{fig:block}(a)), a contradiction to $\bad(X)=0$.
\end{claimproof}

We now find a repetition of the list in which no index changes. Say that a \emph{decrease happens in block $s$} if $x_{s,i}<x_{s-1,i}$ for some colour $i$. By Claim~\ref{cl:mono}, for every colour $i$ the sequence $x_{0,i}\ge x_{1,i}\ge\dots\ge x_{M,i}$ is non-increasing with values in $[n]$, so it strictly decreases at most $n-1$ times. Hence a decrease happens in at most $p(n-1)$ blocks. The $R=p(n-1)+1$ repetitions consist of pairwise disjoint sets of blocks, so there is a repetition $\rho\in[R]$ such that no decrease happens in any of its blocks $(\rho-1)q+1,\dots,\rho q$. Together with Claim~\ref{cl:mono}, this means that for every colour $i$
\[
x_{(\rho-1)q,i}=x_{(\rho-1)q+1,i}=\dots=x_{\rho q,i}=:x_i .
\]
We claim that $Q=\{u_{1,x_1},\dots,u_{p,x_p}\}$ is a multicoloured clique of $H$. Clearly $Q$ contains one vertex of every colour, so it suffices to show that $Q$ contains no forbidden pair. Let $\{u_{i,a},u_{j,b}\}$ be a forbidden pair, say $f_t$ with $t\in[q]$. The repetition $\rho$ contains the block $s=(\rho-1)q+t$ with $f(s)=f_t$. Since $(\rho-1)q\le s-1<s\le\rho q$, we have $x_{s-1,i}=x_{s,i}=x_i$ and $x_{s-1,j}=x_{s,j}=x_j$, so Claim~\ref{cl:test} shows that not both $x_i=a$ and $x_j=b$. That is, $Q$ does not contain both $u_{i,a}$ and $u_{j,b}$. Hence $Q$ contains no forbidden pair and is a multicoloured clique of $H$.

\subsubsection*{Running time and parameter}

The numbers defining the construction satisfy
\[
q\le\binom{p}{2}n^2,\qquad M=q\bigl(p(n-1)+1\bigr),\qquad K=p(n+1)+1,\qquad d=MK,\qquad T=2d+1,
\]
so all of them are polynomial in the size of $H$ (the original graph has $n\ge p$ vertices and the padded graph has $pn$ vertices). The temporal graph has $1+3p+2pn(M+1)$ vertices and $3p+2pn(M+1)$ underlying edges, and for each edge the set of snapshots in which it is present is given explicitly by the table in Step~4 and can be computed in polynomial time. Hence the instance $(\TG,h^*)$ can be constructed in polynomial time.

The underlying graph is a tree, and its branching vertices are $r,v_1,\dots,v_p$, and each has degree at least three, so the parameter of the constructed instance is $k=p+1$, which depends only on the parameter $p$ of the source instance. Together with the equivalence proved above, this is a parameterised reduction from \textsc{Multicoloured Clique} parameterised by $p$ to \textsc{TECS} parameterised by $k$. Since \textsc{Multicoloured Clique} is W[1]-hard parameterised by $p$, \textsc{TECS} is W[1]-hard parameterised by $k$, even when the underlying graph is a tree of radius four.
\end{proof}

\subsection{An exact algorithm for \texorpdfstring{$k+\ell$}{k plus maximum interval length} on general graphs}\label{sec:branch-algorithm}\label{sec:delta}

Our first exact algorithm is parameterised by $k + \ell$, where $\ell$ is the number of snapshots in the longest active period. To see why bounding $\ell$ helps, consider a period that we select at its first snapshot. We pay for it once and know exactly how long it will cover each endpoint. At a branching vertex, several such periods may overlap the current snapshot. Among those already selected, the one ending last tells us how far into the future the vertex is covered. We note that once the choices at the branching vertices are fixed, the remaining path and cycle components can be solved in $O(nT)$ time.

\begin{theorem}\label{thm:branch-algorithms}
Given a temporal graph on $n$ vertices with $T$ snapshots and $L=\sum_{t\in[T]}|E_t|$
edge appearances, we can reconstruct a minimum-cost temporal edge cover sequence in
\[
    O\bigl(nT+(k+1)(T+L)(\ell+1)^k\bigr)
\]
time. The algorithm is FPT in $k+\ell$ and XP in $k$.
\end{theorem}

\begin{proof}
\emph{Demands away from the branching vertices.}
Select all forced periods and discard the demands they cover. Consider a remaining demand at a vertex outside $B$. The vertex has degree at most two in the underlying graph, so, by Lemma~\ref{lem:equal-path}, the demand consists of two unforced periods with the same start and end times. As in Section~\ref{sec:path}, form a graph $J$ whose vertices are the unforced periods. For each remaining demand outside $B$, join its two periods by an edge in $J$. Thus a selection satisfies all these demands precisely when it is a vertex cover of $J$. We include unforced periods that occur only in demands at branching vertices as isolated vertices of $J$.

For a period of an underlying edge $e$ and a branching vertex $v$ incident to $e$, we call the pair consisting of the period and $v$ a \emph{terminal}. Selecting the period supplies coverage at $v$ for its entire duration. Each endpoint of $e$ outside $B$ can give the period at most one neighbour in $J$, namely the period with the same start and end times on the other incident edge. Each endpoint in $B$ gives it one terminal. Hence its degree in $J$ plus its number of terminals is at most two. It follows that each component is a path or a cycle, and all periods in a component have the same active interval. A cycle has no terminals. A path has at most two,
one at either end if the path has more than one vertex. An isolated period can have two terminals when both of its endpoints lie in $B$.

A component with no terminals has no effect on coverage in $B$. For each such component, choose a minimum vertex cover as in Section~\ref{sec:path}. Let $c_0$ be the total cost of these
choices and of the forced periods. The only decisions left concern paths with terminals.

\emph{Choices for one path.}
Consider a path $P$ with at least one terminal. The rest of the graph only needs to know which of its terminal periods are selected. For each terminal, we prescribe a bit, either one if we select its period or zero otherwise. Write $\sigma$ for this choice of bits. There are at most four choices for $\sigma$. Let $c_P(\sigma)$ be the minimum size of a vertex cover of $P$ respecting these bits, or $+\infty$ if no such cover exists. For a single period with two terminals, both bits must agree.

To compute $c_P(\sigma)$, we list the periods of $P$ in path order as $x_1,\ldots,x_s$. Let $d_j(b)$ be the minimum cost of covering the subpath through $x_j$ while respecting $\sigma$, with $x_j$ selected if $b=1$ and omitted if $b=0$. An entry inconsistent with a prescribed bit has value $+\infty$. For the allowed bits, set $d_1(b)=b$. When we extend the subpath to $x_j$, either $x_{j-1}$ or $x_j$ must be selected to cover the new edge. Thus, for $j\ge2$ and each allowed bit $b$, we have $d_j(b)=b+\min\{d_{j-1}(u)\mid u\in\{0,1\}, u+b\ge1\}$.

The minimum of the two final entries is $c_P(\sigma)$. Each choice of bits takes linear time in the length of the path.

We write $I_P=[s_P,e_P]$ to denote the common active interval of the periods on $P$, and $S_P(\sigma)$ for the set of branching vertices incident to the selected terminal periods. Once we choose $\sigma$, a cost of $c_P(\sigma)$ satisfies every demand represented by an edge of $P$ and covers each vertex of $S_P(\sigma)$ throughout $I_P$. If the two ends of the path meet at the same branching vertex, selecting either terminal period supplies coverage there.

\emph{Combining the paths in time order.}
We process the snapshots in order. At snapshot $t$, we process the paths with $s_P=t$ one at a time in any fixed order. For each $v\in B$, let $r_v$ be the number of consecutive snapshots, starting
with $t$, for which the terminal periods selected so far cover $v$. Set $r_v=0$ if none covers $v$ at $t$. For example, $r_v=3$ means that the coverage from these choices extends through $t+2$.
For each vector $(r_v)_{v\in B}$ we store the minimum total cost of the path choices giving that vector and satisfying all demands in earlier snapshots. Forced periods have already been paid for in $c_0$, and we can check their coverage directly.

Before the first snapshot, the all-zero vector has cost zero. When a path $P$ starts at $t$, we try each choice $\sigma$ of finite cost. Add $c_P(\sigma)$ to the entry and, for each
$v\in S_P(\sigma)$, replace $r_v$ by $\max\{r_v,e_P-t+1\}$. We keep the least cost for each
resulting vector. Once all paths starting at $t$ have been processed, we check every $v\in B$ with
$t\in D_v$. If no forced period covers $(v,t)$, we require $r_v>0$. Discard choices that fail this check. To pass to snapshot $t+1$, decrease each positive coordinate by one, again retaining
the least cost for each vector.

Figure~\ref{fig:path-duration-update} illustrates one update when the two terminal
periods of a path are selected.

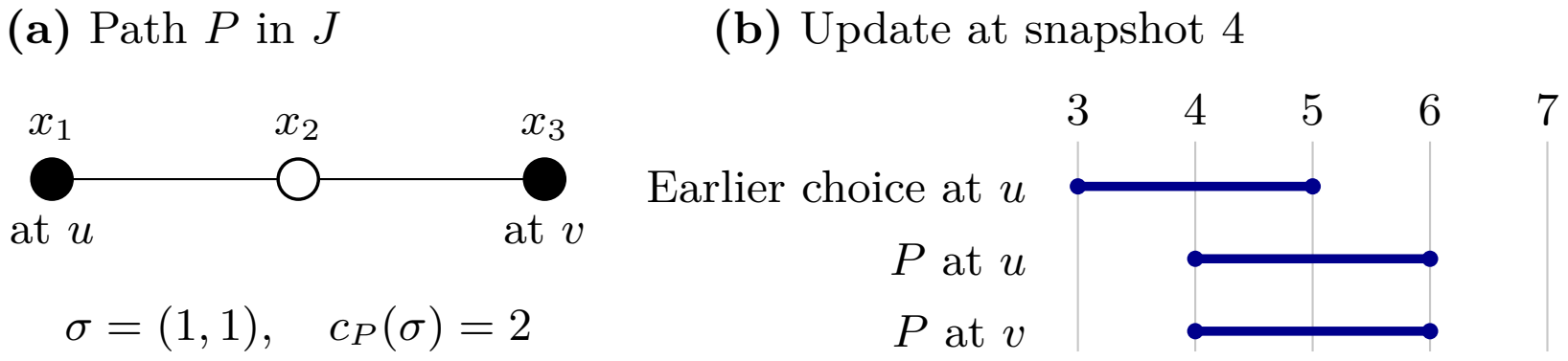
\begin{figure}[htbp]
\centering
\begin{tikzpicture}[x=1cm,y=1cm,font=\small,
    period/.style={circle,draw=black,line width=.65pt,inner sep=2.8pt},
    bar/.style={draw=blue!55!black,line width=1.8pt}]
  \node[anchor=west] at (0,1.75) {\textbf{(a)} Path $P$ in $J$};
  \draw (.45,.73)--(3.85,.73);
  \foreach \xx/\lab/\fillcolour in {.45/x_1/black,2.15/x_2/white,3.85/x_3/black} {
    \node[period,fill=\fillcolour,label=above:$\lab$] at (\xx,.73) {};
  }
  \node[below] at (.45,.60) {at $u$};
  \node[below] at (3.85,.60) {at $v$};
  \node at (2.15,-.30) {$\sigma=(1,1),\quad c_P(\sigma)=2$};
  \begin{scope}[xshift=4.88cm]
    \node[anchor=west] at (0,1.75) {\textbf{(b)} Update at snapshot $4$};
    \foreach \xx/\snap in {2.65/3,3.46/4,4.27/5,5.08/6,5.89/7} {
      \draw[black!22,line width=.4pt] (\xx,-.46)--(\xx,.99);
      \node at (\xx,1.21) {$\snap$};
    }
    \foreach \yy/\txt/\leftx/\rightx in
      {.68/{Earlier choice at $u$}/2.65/4.27,.18/{$P$ at $u$}/3.46/5.08,
       -.32/{$P$ at $v$}/3.46/5.08} {
      \node[anchor=east] at (2.42,\yy) {\txt};
      \draw[bar] (\leftx,\yy)--(\rightx,\yy);
      \fill[blue!55!black] (\leftx,\yy) circle (1.6pt) (\rightx,\yy) circle (1.6pt);
    }
  \end{scope}
\end{tikzpicture}
\caption{Combining a path choice with earlier coverage at branching vertices $u$
and $v$. The filled vertices in (a) are selected periods. Together they cover both
edges of $P$ and supply coverage at both terminals throughout $I_P=[4,6]$.
In (b), an earlier choice already covers $u$ through snapshot $5$. Selecting the two
periods costs two and changes $(r_u,r_v)$ from $(2,0)$ to $(3,3)$ at snapshot $4$.
Advancing to snapshot $5$ gives $(2,2)$.}
\label{fig:path-duration-update}
\end{figure}

To see why this information suffices, consider some branching vertex $v$. Every path processed so far has already started. Each previously selected terminal period that covers $v$ at or after $t$
covers $v$ from $t$ through its end. The union of these intervals is empty if $r_v=0$, and is $[t,t+r_v-1]$ otherwise. Consequently two partial solutions with the same vector permit exactly the same future choices. The cost of a path supplying two branching vertices was charged once, when the path was processed. By Lemma~\ref{lem:normal}, an optimum selects whole periods and
hence specifies one of the choices tried for every path. Conversely, the path covers satisfy the demands outside $B$, and the snapshot checks ensure coverage in $B$. Adding $c_0$ to the least cost surviving the final snapshot therefore gives the optimum.

\emph{Running time and reconstruction.}
We use the snapshot adjacency lists of Theorem~\ref{thm:fast}. Reading them and labelling
each edge appearance with its active period takes $O(nT+L)$ time. For example, with
numbered vertices we can list each edge appearance once in snapshot order, then
use two stable counting sorts to group appearances by their two endpoints (smaller
endpoint first). Within each group the
appearances remain in snapshot order, so consecutive runs give the active periods.
The groups also give the underlying degrees. A scan of the snapshot lists marks the
periods forced by degree-one vertices. A second scan records which demands still
need coverage and adds the corresponding edges to $J$ for vertices outside $B$.
To avoid inserting an edge of $J$ twice, it suffices to check the at most two
neighbours already stored for a period. There are at most $L$ periods, and we
compute at most four vertex covers per path, each in time linear in the path length.
We list the paths by their starting snapshot in $O(T+L)$ time. All this
preprocessing takes $O(nT+L)$ time.

Let $W$ be the largest number of distinct reachable vectors in the table at any
one step. There is one update for each path with a terminal and one for each
snapshot, hence at most $L+T$ updates. A path update produces at most four
successors per vector. A snapshot update checks the outstanding demands at the
$k$ branching vertices and decreases the positive coordinates. In either case,
producing the successors takes $O((k+1)W)$ time.

Within the same time bound we can group equal successor vectors and keep a
predecessor attaining the minimum total cost for each vector. Start with one group containing all successors. For each coordinate
in turn, split each current group into buckets according to the value of that
coordinate. The values lie in $\{0,\ldots,T\}$, so we allocate the bucket array
once. For each group we list the buckets touched and empty only those buckets
before reusing the array. Each coordinate therefore takes time linear in the
number of successors. After the last coordinate, each group contains exactly
the records for one vector. When $k=0$, all records already form one group.

The running time for a table of maximum size $W$ is consequently
$O(nT+(k+1)(T+L)W)$. Each of the $k$ coordinates lies between zero and $\ell$,
so $W\le(\ell+1)^k$, giving the stated bound. Since $\ell\le T$ and the snapshots
are explicit, the algorithm is also XP in $k$. Following the stored predecessors
recovers one choice per path. The path tables then recover the selected periods
in $O(L)$ time. To write the cover, initialise $T$ empty lists and append each
selected edge to the lists for the snapshots of its selected periods. This takes
$O(T+L)$ further time.
\end{proof}

We can obtain two further running-time bounds by counting the reachable entries in the table of Theorem~\ref{thm:branch-algorithms}. Even when active periods are long, few edges may be active at a branching vertex in the current snapshot. Only those edges can determine its positive remaining coverage durations.
Recall that $\Delta$ is the maximum degree of any vertex in any snapshot, let $F_t$ be the set of edges in $G_t$ incident to at least one branching vertex, and let $f=\max_{t\in[T]}|F_t|$. The first bound below counts possible durations separately at each vertex. The second counts the active edges that determine the set of possible combinations.

\begin{theorem}\label{thm:delta}
At each step of snapshot $t$, the table of Theorem~\ref{thm:branch-algorithms}
has at most $\min\{(1+\min\{\ell,\Delta\})^k,2^{|F_t|}\}$ reachable entries.
Consequently, the same algorithm reconstructs a minimum-cost temporal edge
cover sequence in
\[
    O\Bigl(nT+(k+1)(T+L)\min\bigl\{(1+\min\{\ell,\Delta\})^k,2^f\bigr\}\Bigr)
\]
time. In particular, it is FPT both in $k+\Delta$ and in $f$ alone.
\end{theorem}

\begin{proof}
We count only reachable vectors, since these are the entries stored by the algorithm. At any step of snapshot $t$, a
positive coordinate $r_v$ is the remaining duration of a selected terminal period on some edge
incident to $v$. Each edge $e$ incident to $v$ and active at time $t$ has exactly one period $[s,z]\in A_e$ containing $t$, and thus can contribute only the value $z-t+1$. There are at most $\deg_{G_t}(v)\le\Delta$
such edges, and all positive durations lie in $[\ell]$. Including zero, there are at most $1+\min\{\ell,\Delta\}$ values for each of the $k$ coordinates. This gives the first bound.

For the second bound, fix any step at time $t$, even if only some of the paths starting at $t$ have been processed. Let $X$ consist of the edges in $F_t$ whose current periods have been selected as terminal periods on those paths or on paths processed earlier. Given $X$, we can recover $r_v$ for every $v\in B$ by taking the maximum remaining duration among the edges of $X$
incident to $v$, with value zero if there are none. An edge with both endpoints in $B$ contributes to both coordinates through the same selection. Thus every reachable vector comes
from a subset of $F_t$, giving at most $2^{|F_t|}$ entries at this step. Taking the smaller of the two bounds and using $|F_t|\le f$ gives a uniform bound on the maximum table size $W$. Substituting it into $O(nT+(k+1)(T+L)W)$ from the proof of Theorem~\ref{thm:branch-algorithms} gives the stated running time.
The factor $k+1$ is polynomial in the input size since $k\le n$. Since each of the $k$ branching vertices has at most $\Delta$ active incident edges at a time, $f\le k\Delta$. Also, $F_t$ is always a subset of the underlying edges incident to $B$, so the algorithm is FPT in the total number of
such edges.
\end{proof}

\subsection{Lifetime and underlying treewidth}\label{sec:width}

Our final result is an algorithm parameterised by the lifetime of the graph plus the underlying treewidth.
We finish with a different way of combining partial covers. In a \emph{tree decomposition} of
the underlying graph, each node of a tree carries a set of vertices called a \emph{bag}. Both
endpoints of every edge must occur together in some bag, and the bags containing any given
vertex must form a nonempty connected subtree. The width is the largest bag size minus one. The
treewidth $\kappa$ is the minimum width over all such decompositions. A bag separates the part
of the graph processed below it from the rest. For each vertex in the bag we therefore record
the snapshots in which the processed part already covers it. A small bag and a short lifetime
together bound the number of possible records.

\begin{theorem}\label{thm:tw}
\textsc{TECS} is FPT in $T+\kappa$. Given a width-$w$ tree decomposition, an
optimum can be reconstructed in $2^{O((w+1)T)}$ times a polynomial in the explicit graph and
decomposition input sizes.
\end{theorem}
\begin{proof}
We convert the given tree decomposition into a \emph{nice tree decomposition} with
edge-introduction nodes. We root the decomposition and process it from the leaves
towards the root. Write $X_x$ for the bag at node $x$. In a nice tree decomposition, the root bag is empty, and
every node $x$ has one of the following forms.
\begin{itemize}
\item \emph{Leaf.} The node has no children and $X_x=\emptyset$.
\item \emph{Introduce-vertex node.} The node has one child $y$ and
$X_x=X_y\cup\{v\}$ for a vertex $v\notin X_y$. Moving from $y$ to $x$ adds $v$ to the bag.
\item \emph{Forget-vertex node.} The node has one child $y$ and
$X_x=X_y\setminus\{v\}$ for a vertex $v\in X_y$. Moving from $y$ to $x$ removes $v$ from the bag.
\item \emph{Introduce-edge node.} The node has one child $y$ with $X_x=X_y$.
The node is assigned one underlying edge $uv$ with $u,v\in X_x$.
Each underlying edge is assigned to exactly one such node.
\item \emph{Join node.} The node has two children $y$ and $z$ with
$X_x=X_y=X_z$. The child subtrees can share graph vertices only in this common bag.
\end{itemize}

We obtain this form by replacing each node with several children by a binary tree of copies of its bag. At each branching node, keep a copy of its bag at the start of each child branch so that both children have the parent's bag. Along each connection between different bags, remove the vertices outside their intersection one at a time, then add the vertices of the destination bag one at a time. Add chains ending in empty bags at the root and leaves, and contract any node with a single child of the same bag. Finally, assign each underlying edge to a bag containing both endpoints. Insert a copy of that bag immediately above it for each assigned edge, making a chain if needed. Each inserted copy introduces one edge. These operations preserve the connected set of bags containing each vertex, and every inserted bag has size at most $w+1$.

Using this decomposition, we can now compute a temporal edge cover sequence. For each vertex $v\in X_x$, let $M_v\subseteq[T]$ be the set of snapshots in which $v$ is covered by the periods selected for edges introduced at or below $x$. For each collection of sets $(M_v)_{v\in X_x}$, store the least cost of choices giving exactly these sets and covering all demands of vertices that
appear in the subtree rooted at $x$ and are absent from $X_x$. By connectedness, such vertices occur only within this subtree, so all their incident edges are introduced there. An unattainable entry has value $+\infty$. The empty leaf has one entry, of cost zero. We compute the other entries as follows, keeping the least cost whenever several choices give the same collection.
\begin{itemize}
\item \emph{Introduce a vertex $v$.} The child subtree contains no occurrence of $v$, so set
$M_v=\emptyset$.
\item \emph{Introduce an edge $e=uv$.} Choose a subset $S_e\subseteq A_e$ of its active
periods. Add $|S_e|$ to the cost and add all times in $\bigcup_{[s,z]\in S_e}[s,z]$ to both
$M_u$ and $M_v$. By Lemma~\ref{lem:normal}, these choices include an optimum.
\item \emph{Forget a vertex $v$.} The bags containing $v$ all lie in the child subtree. This is therefore
the last point at which we need to check its coverage. Keep the entry precisely
when $D_v\subseteq M_v$, and drop $M_v$ from the collection.
\item \emph{Join two children.} Combine each pair of child entries by taking the union of their
covered times at each bag vertex and adding their costs. A vertex occurring in both subtrees
must be in the common bag, and each edge is introduced only once. Thus the union records
coverage on both sides and the sum charges each selected period once.
\end{itemize}
These rules give the stated minimum for each entry by induction from the leaves. At the empty
root every vertex has been forgotten, so its entry is the optimum. Storing the choices attaining
the minima lets us recover the selected periods.

Each bag has at most $w+1$ vertices, with at most $2^T$ possible sets of times per vertex. This
gives at most $2^{(w+1)T}$ entries. At a join we try at most $2^{2(w+1)T}$ pairs, and at an edge
introduction we try at most $2^T$ subsets per entry since $|A_e|\le T$. This gives the claimed
running time. If a decomposition is not supplied, we use the algorithm of Bodlaender et
al.~\cite{tw}, trying successive width bounds until it returns a decomposition. By the time the
bound reaches $\kappa$, we obtain one of width at most $5\kappa+4$ in FPT time parameterised by
$\kappa$. Substituting this width gives fixed-parameter tractability in $T+\kappa$.
\end{proof}

\bibliography{bib}

\end{document}